\documentclass[
    aps,
    prx,
    10pt,
    twocolumn,
    a4paper,
    floatfix,
    longbibliography
]{revtex4-2}
 
\usepackage{graphicx}
\usepackage{xcolor}
\usepackage{enumitem}
\usepackage{float}
\usepackage{caption}      
\usepackage{subcaption}
\usepackage{amsmath}
\usepackage{amssymb}
\usepackage{dsfont}
\usepackage{bbm}
\usepackage[export]{adjustbox}
\usepackage[autostyle=false]{csquotes}

\usepackage{tikz}
\usetikzlibrary{quantikz2}
\usepackage{tikzit}
\tikzstyle{tikzfig}=[baseline={([yshift=-0.25em]current bounding box.center)},scale=0.5]

\tikzstyle{Z dot}=[fill=white, draw=black, text=black, shape=circle, inner sep=1pt, minimum size=2mm]
\tikzstyle{X dot}=[fill=black, draw=black, text=white, shape=circle, inner sep=1pt, minimum size=2mm]
\tikzstyle{dot2}=[fill=black, draw=none, shape=circle, inner sep=0pt, minimum size=1.1mm, tikzit fill={rgb,255: red,85; green,85; blue,85}]
\tikzstyle{dot}=[fill=black, draw=none, shape=circle, inner sep=0pt, minimum size=0.4mm, tikzit fill={rgb,255: red,170; green,170; blue,170}]
\tikzstyle{hbox}=[fill=white, draw=black, text=black, shape=rectangle, inner sep=1pt, minimum size=2mm]

\tikzstyle{zxmeter}=[fill=white, draw=black, shape=rectangle, minimum width=5mm, minimum height=3.5mm, tikzit draw={rgb,255: red,220; green,0; blue,0}]
\tikzstyle{zxtarg}=[fill=black, draw=black, shape=circle, minimum size=2mm, tikzit draw={rgb,255: red,220; green,0; blue,0}]

\tikzstyle{wire}=[-]
\tikzstyle{classical}=[-, double, double distance=0.8pt, tikzit draw={rgb,255: red,220; green,0; blue,0}]
\tikzstyle{hadamard edge}=[-, dashed]

\usetikzlibrary{arrows.meta}
\tikzset{
  zxmeter/.style={draw=black, fill=white, rectangle, inner sep=0pt,
    minimum width=5mm, minimum height=3.5mm,
    path picture={
      \draw ([shift={(.7mm,-.4mm)}]path picture bounding box.west)
        to[bend left=50] ([shift={(-.7mm,-.4mm)}]path picture bounding box.east);
      \draw[-{Latex[scale=0.5]}] ([shift={(0mm,-.7mm)}]path picture bounding box.center)
        -- ([shift={(-.7mm,1.3mm)}]path picture bounding box.east);
    }},
  zxtarg/.style={draw=black, circle, inner sep=0pt, minimum size=2mm,
    path picture={
      \draw (path picture bounding box.north) -- (path picture bounding box.south)
            (path picture bounding box.west)  -- (path picture bounding box.east);
    }},
}
 
\newcommand{\set}[1]{\ensuremath{\mathcal{#1}}}
\DeclareMathOperator{\Tr}{Tr}

\usepackage{hyperref}
\hypersetup{
 colorlinks=true,
 linkcolor=blue,
 citecolor=blue,
 filecolor=magenta,
 urlcolor=cyan
}
\usepackage[nameinlink]{cleveref}   
 
\definecolor{objBG}{HTML}{F5C461}
\definecolor{objFG}{HTML}{6E0A14}
\definecolor{cirBG}{HTML}{E0EDF4}
\definecolor{cirFG}{HTML}{453D9E}

\newtheorem{lemma}{Lemma}
\newtheorem{cor}[lemma]{Corollary}
\newtheorem{proposition}[lemma]{Proposition}   

\newtheorem{rem}[lemma]{Remark}
 
\crefname{equation}{Eq.}{Eqs.}
\Crefname{equation}{Eq.}{Eqs.}
 
\makeatletter
\DeclareRobustCommand{\qed}{%
  \ifmmode 
  \else \leavevmode\unskip\penalty9999 \hbox{}\nobreak\hfill
  \fi
  \quad\hbox{\qedsymbol}}
\newcommand{\openbox}{\leavevmode
  \hbox to.77778em{%
  \hfil\vrule
  \vbox to.675em{\hrule width.6em\vfil\hrule}%
  \vrule\hfil}}
\newcommand{\qedsymbol}{\openbox}
\newenvironment{proof}[1][\proofname]{\par
  \normalfont
  \topsep6\p@\@plus6\p@ \trivlist
  \item[\hskip\labelsep\itshape
    #1.]\ignorespaces
}{%
  \qed\endtrivlist
}
\newcommand{\proofname}{Proof}
\makeatother
 
\newcommand{\inlinecircle}{\tikz[baseline=-0.7ex]\draw[fill=black] (0,0) circle (1.5pt);}

\newcommand{\reffigure}[1]{\hyperref[#1]{Fig.~\ref*{#1}}}
\newcommand{\refsect}[1]{\hyperref[#1]{Sec.~\ref*{#1}}}
\newcommand{\refappendix}[1]{\hyperref[#1]{Appendix~\ref*{#1}}}
\newcommand{\reftable}[1]{\hyperref[#1]{Table~\ref*{#1}}}

\def\path{./images}

\begin{document}

\title{Practical quantum circuit knitting:\\fewer cuts, faster compilation, and optimal techniques}
\author{Matteo Bacci}
\affiliation{University of Jyväskylä}

\begin{abstract}
Circuit knitting (or cutting) is a set of promising techniques that suffer an unavoidable exponential cost in the amount of cuts performed. This article provides new templates to rewrite blocks of multi-control arbitrary gates in such a way that only a single two-qubit gate needs to be cut, reduces the compilation overhead by an exponential factor by compiling a single template, reviews the state-of-the-art to highlight the techniques with the least statistical overhead, and provides new formal insight from an information theoretical perspective.
\end{abstract}

\maketitle

\section{Introduction}
\label{introduction}
Most quantum algorithms of practical interest require resources far beyond those of available hardware, and this issue is unlikely to be solved solely by building larger monolithic quantum processing units (QPUs). In particular:
\begin{itemize}
\item Current QPUs have hundreds to thousands of physical qubits, whose error rates limit the size of the circuits that can be executed reliably.
\item In the near future, early fault-tolerant QPUs are expected to provide at most hundreds of logical qubits, since quantum error correction requires tens to thousands of physical qubits per logical one.
\item In the far future, the size of a single monolithic QPU is expected to be bounded by practical rather than fundamental limitations. Although the threshold theorem allows arbitrarily large computations when errors are sufficiently weak and local, keeping error rates uniformly low becomes harder as the number of qubits grows due to crosstalk, fabrication variability, and correlated noise. Moreover, the classical infrastructure required to operate the device (cryogenic, optical, or vacuum systems, control and readout electronics, calibration, and real-time decoding) grows with the system size. Architectures that reduce some of these costs typically do so at the expense of others.
\end{itemize}

The most promising \textbf{software} solution focuses on finding optimal ways to cut a large circuit into several small subcircuits that can be independently run on chips without any shared quantum channel. The current literature calls these protocols \textit{circuit cutting} or \textit{knitting} \cite{Peng_2020, PhysRevA.109.052440, Schmitt2025cuttingcircuits}. This solution still lacks proper integration into the current compilation pipeline, even though initial attempts have already been released \cite{10.1145/3445814.3446758, 10.1145/3622781.3674179, qiskit-addon-cutting}. On the \textbf{hardware} side, the most promising solution stops looking into novel ways to increase monolithic chip sizes and tries to connect multiple ones with few quantum channels. The current literature calls this cluster architecture \textit{modular}, \textit{multi-core} or \textit{chiplet} \cite{czph-xpzs, 9923784, 10181589}. It is important to highlight how these two solutions, both under the umbrella term of distributed quantum computing, mutually enforce each other, although they affect different layers of the quantum community: the core essence of knitting a circuit is to reduce the number of quantum channels between multiple partitions, and it is not mandatory to completely remove them. Throughout this article, we will focus on circuit knitting, without considering modular architectures.

This article is organized as follows:
\begin{enumerate}
    \item \textbf{Introduction}. We contextualize circuit knitting as a possible solution to the scaling issue. We define the requirements the hardware should meet to implement these techniques.
    \item \textbf{Theoretical insight}. Knitting is a set of techniques that does not revolve around quasi-probability distribution (QPD) alone: we formalize the implicit usage of trace preservation and positiveness of current techniques. We explain the statistical overhead introduced by such a technique. We go through the algorithmic limitations of these techniques, and mention some use-cases of QPD, not limited to circuit cutting.
    \item \textbf{Algorithmic insight}. We introduce new templates to reduce the number of cuts needed for a block of multi-controlled arbitrary gates (MCU). We introduce template compilation for cutting techniques, which reduces the compilation time by an exponential factor.
    \item \textbf{Techniques}. We review current state-of-the-art gate and wire cutting techniques with optimal statistical overhead.
    \item \textbf{Conclusions and future directions}. We highlight interesting research opportunities that have not yet been explored.
\end{enumerate}

\subsection{Hardware assumptions}
Most practically relevant quantum algorithms are expected to require some form of quantum error correction (QEC), which relies on high fidelity native gates, repeated mid-circuit measurements, classical post-processing, real-time classically conditioned Clifford gates, and a large number of ancillas. Therefore, we can assume that these hardware requirements will be optimized in the future. Circuit knitting addresses a different bottleneck, namely a limited number of qubits per device, and can be applied with or without fault tolerance. Its hardware requirements form a subset of those of QEC, since it only requires some ancillas, post-processing, few mid-circuit measurements and, depending on the technique, few to no classically conditioned Pauli corrections. For this reason, we will neglect fidelity considerations, assume the presence of ancillas, and treat mid-circuit measurements as slower but viable operations. Since the sampling overhead of knitting techniques grows exponentially with the number of cuts, the goal is to cut as little as possible. On noiseless hardware without error correction, the few classically conditioned Pauli corrections introduced by circuit knitting can be handled in two ways:
\begin{enumerate}
    \item Pauli-tracking, i.e.\ propagating the corrections to the end of the circuit and accounting for them in post-processing. This requires all the gates they need to commute with to be Clifford. Since Pauli gates can spread to different qubits when commuted with multi-qubit gates, even in our case of few corrections it is safe to require that all the circuit after they first appear is Clifford. This can be achieved by injecting magic states instead of implementing non-Clifford gates directly on the data qubits. Injecting magic requires us to introduce conditional Clifford gates that cannot be tracked in the post-processing, since they can change the very basis on which we should be measuring. Let us consider $T$ injection on $\ket{q_0}$:
    \begin{equation}
    \begin{quantikz}
    \lstick{$\ket{q_0}$} &[-0.2cm] \gate{T} &[-0.2cm]&[-0.5cm] \midstick[2,brackets=none] {=} \setwiretype{n} &[-0.3cm]&\lstick{$\ket{q_0}$} &[-0.2cm]\setwiretype{q}&[-0.2cm] \ctrl{1} & [-0.2cm]& \gate{S} &[-0.2cm] \\
    \lstick{$\ket{+}$} & \setwiretype{n} & &&&\lstick{$\ket{+}$}& \gate{T}\setwiretype{q} & \targ{} & \meter{}\wire[r][1]["m"{below,pos=0.3, yshift=-0.1cm}]{c} & \ctrl[vertical wire=c]{-1}\setwiretype{n} &
    \end{quantikz}
\end{equation}
    where $m$ is the classical bit, outcome of the measurement on the ancilla. Conditioned Clifford corrections can only be deferred cheaply while they remain diagonal before a computational-basis readout (e.g. $S^\dagger Z S = Z$). Once they propagate through non-diagonal or entangling gates, as in:
    \begin{equation}
    \begin{quantikz}
    \lstick{$\ket{q_0}$} & [-0.2cm] & \ctrl{1} & [-0.2cm]\midstick[2,brackets=none]{=} & [-0.2cm]\ctrl{1} & \ctrl{1}\gategroup[2,steps=2,style={dotted,draw=black,thick,rounded corners,inner xsep=4pt,inner ysep=6pt}, label style={label position=left,anchor=north,xshift=-1.5cm,yshift=-0.9cm}]{conditioned on $m$} & \gate{S} & \\
    \lstick{$\ket{q_1}$} & \gate{S^{m}} & \targ{} & & \targ{} & \control{} &    \gate{S} &
    \end{quantikz}
    \end{equation}
    they turn the ideal observable $\langle O\rangle_{\rm ideal}=\bra{\psi}C_m^\dagger O C_m\ket{\psi} $
    into an outcome-dependent measured observable $C_m^\dagger O C_m$ that may act on many qubits, where $C_m$ are the classically conditioned corrections that were not applied during the run. Since $m$ is only known after the shot, the measurement basis cannot be adapted in advance; randomized measurements still yield unbiased estimates, but with a variance growing exponentially with the support of $C_m^\dagger O C_m$, which in the worst case has spread to all qubits. For this reason, we feel the only viable solution is to apply the possibly-many classically-conditioned Cliffords on the spot through dynamic circuitry. 
    \item Applying the few Pauli corrections on the spot through dynamic circuits. In this case, the circuit is not forced to be Clifford, so no magic injection is required.
\end{enumerate}
In practice, both cases lead to dynamic circuitry, which is also required by QEC. The only difference is the presence of magic state injection, which is strictly required by QEC, but not by knitting techniques.

Knitting techniques neither require nor favor any specific device connectivity. However, since cutting a circuit requires classical algorithms to find the optimal cutting strategy and points, connectivity constraints can widely change the weights of the cost function such an algorithm is minimizing. This is especially true on devices with nearest-neighbour connectivity, such as most superconducting processors, since gates between distant qubits must be routed at a cost that grows with their distance: this can make cutting them comparatively more attractive. 

\subsection{Notation}
In the following, we will study local operations (LO) and local operations with classical communication (LOCC). In the traditional sense, those classes refer to channels, which are completely positive trace preserving (CPTP) maps; for our mathematical description, we need to extend them to general maps which might be hermitian preserving (HP) and trace non increasing (TN). Ref.~\cite{38mx-36k6} looks at what we execute on the quantum computer and considers quantum instruments by introducing LO$^\star$ and LOCC$^\star$ to include the classical bit from mid-circuit measurements. Classical side information -- if used for postprocessing -- breaks trace preservation and possibly the positiveness too; since this is our use-case, we feel it is best to adopt a more general nomenclature, instead of saying what we will do to our LO$^\star$ and LOCC$^\star$ channels. We will refer to LO$_{\rm X}$ and LOCC$_{\rm X}$ with X the class of the local channel postprocessed by the classical side information; we will omit X when we refer to plain channels. Note that a trace condition alone does not characterize such maps: for maps that are not positive, $\Tr\mathcal{E}(\rho)\leq1$ does not bound the output (e.g.\ the transpose is trace preserving but has diamond norm $2$, see \cref{transpose_eq} for a QPD for it). Grouping the instruments $\mathcal{G}_k$ by the sign of their post-processed weights $a_k$ gives $\mathcal{E}=\mathcal{G}_+-\mathcal{G}_-$ with $\mathcal{G}_\pm \in \text{CP}$ \footnote{The weight 0 part of the instrument is split in half, and each half is added to the +1 and -1 outcomes, see Lemma 3 of Ref.~\cite{38mx-36k6}}, and since for our use-cases $|a_k|\leq1$ (see \refappendix{QIT_proof}), $\mathcal{G}_+ +\mathcal{G}_- \in \text{TN}$ as well. Hermitian-preserving maps of this form are exactly those with diamond norm $\lVert\mathcal{E}\rVert_\diamond\leq1$ as Lemma 1 of Ref.~\cite{Regula2021operational} implies \footnote{M$_\pm$ are the Choi operators of $\mathcal{G}_\pm$ and, since $\mathcal{G}_+ +\mathcal{G}_- \in \text{TN}$, then $\mu=1$}, i.e.\ maps that do not increase the trace norm, even when acting on part of a larger system; conversely, each such map can be implemented as a two-outcome instrument whose outcomes are weighted by $\pm1$. We will refer to this class as HP$_{\leq 1}$.

\section{Theoretical insight}
\label{theor_sect}

Knitting (or cutting) a circuit refers to the set of techniques aimed at clustering the entanglement and information flow of the circuit by decomposing a global signaling entangling gate into local ones, and by using mid-circuit tomography to untie inputs and outputs of such gates. Both will be covered in this article. By performing these techniques multiple times, we can separate the original circuit into smaller sub-circuits that, if no classical communication is required, can even run sequentially on the same QPU. Unfortunately, the existing literature \cite{Peng_2020, 10236453, Brenner_2025, Schmitt2025cuttingcircuits, PRXQuantum.5.040308, Ufrecht2023cuttingmulticontrol, Mitarai_2021, Lowe2023fastquantumcircuit, PhysRevA.109.052440, PRXQuantum.6.010316} primarily focuses on providing optimal quasi-probability decompositions (QPDs), without highlighting the role of pivotal mathematical properties of the maps involved in the decomposition. In the following subsections, we make clear how trace non-increasing (TN) maps are required to cut a circuit, and what is the cost of such techniques. The most general way to describe quantum operations is to consider quantum instruments, as done in Ref.~\cite{38mx-36k6}. Although our approach does not involve quantum instruments, it still covers the same set of operations and highlights the action of postprocessing; we ultimately reach the same conclusions (see \refappendix{QIT_proof}).

\subsection{Quasi-probability decomposition and post-processing}

We start by distinguishing entangling and signaling maps, since these properties are treated differently depending on the specific knitting protocol.

\textbf{Entanglement} is a property of states and maps. A state is entangled across the cut if it is not separable. A separable state is defined as a convex mixture of products $\rho^{AB}_{sep} = \sum_i p_i \, \rho^A_i \otimes \rho^B_i$, where the only information $B$ would possibly need to know when choosing its local (LO) operation, is the classical bit $i$ from $A$; the whole protocol is made of local operations and classical communication (LOCC). A map is called entangling if it can turn a separable input into an entangled output. This implies that checking the entanglement between the input qubits alone is not enough. Let us pick a SWAP gate to explain the last statement. Given a product state of two qubits, SWAP exchanges their state $|\psi\rangle_A|\varphi\rangle_B\ \mathrel{\raisebox{-0.7ex}{$\xrightarrow{\ \rm SWAP\ }$}}\ |\varphi\rangle_A|\psi\rangle_B$; the output is again a product state. Now, let each party first entangle their input qubit with a reference qubit that stays on their own partition. Alice prepares a Bell pair $\phi$ between $A$ and $A'$, and Bob $\phi'$ between $B$ and $B'$. At this point, there is still no entanglement between the parties. If we apply SWAP on $A$ and $B$: $|\phi\rangle_{AA'}\,|\phi'\rangle_{BB'}\ \mathrel{\raisebox{-0.7ex}{$\xrightarrow{\ \mathrm{SWAP}_{AB}\ }$}}\ |\phi\rangle_{BA'}\,|\phi'\rangle_{AB'}$, each reference is now maximally entangled with the data qubit of the other party, proving that SWAP is an entangling gate. However, this should not be confused with entanglement swapping.

\textbf{Signaling} is a property of maps. A map signals if the local output of one party depends on the local input of the other party. A state has no input, so it cannot signal. Therefore, preparing a Bell pair is an entangling but nonsignaling map. Note that for unitary gates these two definitions coincide. More formally, let $\set{E}: \set{L}(\set{H}_A \otimes \set{H}_B) \rightarrow \set{L}(\set{H}_A \otimes \set{H}_B)$ be a CPTP map, that is, a channel on a bipartite system.
We say that $\set{E}$ is not signaling, i.e.\ nonsignaling, from $A$ to $B$ if there exists a channel $\Phi:\set{L}(\set{H}_B) \rightarrow \set{L}(\set{H}_B)$ on the second system $B$ such that $\Tr_A[\set{E}(\varrho_{AB})] = \Phi(\Tr_A[\varrho_{AB}])$.
In other words, the marginal on Bob's side is completely independent of what happens on Alice's side. The absence of such a map implies that the channel $\set{E}$ is signaling.
Signaling from $B$ to $A$ is defined in a similar way. This can also be understood in the Choi picture, where the Choi state must have trivial reduced states.

In addition, when talking about gate decomposition, we need to focus on decomposing superoperators, instead of unitary gates. Let us pick as an example a CX acting on 2 arbitrary qubits. We could trivially decompose it into a superposition of local gates:
\begin{equation}
\begin{split}
U & = \ket{0}\bra{0} \otimes I + \ket{1}\bra{1} \otimes X \\
& = \left( \frac{I + Z}{2} \right) \otimes I + \left( \frac{I - Z}{2} \right) \otimes X \\
& = \frac{1}{2} \left( I \otimes I \right) + \frac{1}{2} \left( Z \otimes I \right)  + \frac{1}{2} \left( I \otimes X \right) - \frac{1}{2} \left( Z \otimes X \right)
\end{split}
\label{gate_decomposition_cnot}
\end{equation}
However, independently computing the 4 different branches will lead to the wrong result, since mixed terms will be neglected. To see this clearly, given \cref{gate_decomposition_cnot}, we can rewrite $ U \coloneq \sum_{i} u_{i} U_{i}$ where $U_{i} \coloneq$ LO(A,B). The expectation value of an arbitrary observable $O$ will be:
\begin{equation}
    \bra{\psi} U^{\dagger} O U \ket{\psi} = \sum_{ij} u_{i}^* u_{j} \bra{\psi} U_{i}^{\dagger} O U_{j} \ket{\psi}
\end{equation}
We can overcome the issue by linearly decomposing the associated superoperator $\mathcal E \coloneq \sum_i c_i \mathcal E_i$, which evolves the density matrix as $\mathcal E(\rho)=U\rho U^\dagger$. This leads to the following equation, without any mixed term:
\begin{equation}
    Tr(O \mathcal E(\rho)) = \sum_i c_i Tr(O \mathcal E_i(\rho)) = \sum_i c_i \bra{\psi} U_{i}^{\dagger} O U_i \ket{\psi}
\end{equation}

In the gate cutting case, we want to decompose a signaling entangling global superoperator $\mathcal{E}^{AB}_{sign} \in \mathrm{CPTP}$ into an affine combination of local executable maps that need real-time classical communication or post-processing. As a first guess, we may want to write:
\begin{equation}
    \mathcal{E}^{AB}_{\text{sign}} = \sum_i c_i \, \mathcal{E}_i^{A} \otimes \mathcal{E}_i^{B}, \qquad c_i \in \mathbbm{R}, \quad \sum_i c_i = 1
\label{equation_1}
\end{equation}
In order to understand whether we can directly execute $\mathcal E_i^A$ and $\mathcal E_i^A$ on a QPU (i.e. if they are CPTP), we cite Lemma 1 of Ref.~\cite{PhysRevA.88.022318}, which states that a superoperator is a nonsignaling channel iff it can be written as an affine combinations of product channels:
\begin{equation}
    \mathcal{E}^{AB}_{\text{no-sign}} = \sum_i c_i \, \mathcal{E}_i^{A} \otimes \mathcal{E}_i^{B},
    \quad c_i \in \mathbbm{R}, \quad \sum_i c_i = 1
\label{equation_2}
\end{equation}
with $\mathcal{E}^{AB}_{no-sign},\,\mathcal{E}_i^{A},\, \mathcal{E}_i^{B} \in \text{CPTP} \,\, \forall i$. \cref{equation_2} implies that we can always address the entangling property of a map by using QPD. Since Lemma~2 of Ref.~\cite{PhysRevA.88.022318} states that global HPTP maps are affine combinations of global CPTP ones, the only way to handle the signaling property of \cref{equation_1} is to lift the trace preservation constraint from $\mathcal E_i^A$ and $\mathcal E_i^B$; this can easily be seen since, by writing an affine combination of HPTP maps as another affine combination of CPTP maps, we fall on \cref{equation_2} again. We prove in \Cref{lemma_1_app_A} that it is enough for them to be CPTN, and in \Cref{prop:one-way} that it is enough just for the signaling map to be CPTN, thus connecting the signaling direction with trace preservation. As an example, we can take a single term from the QPD of Ref.~\cite{Mitarai_2021} \footnote{In Figure 1 and Figure 2 we see $\sum_{\alpha \in \{\pm 1\}} \alpha_1 \alpha_2 \big( ... \big)$. The pieces $I + \alpha_i A_i$ are measurements on $A_i$ with eigenvalues $\alpha_i\in\{-1,1\}$. In Figure 2 they provide the explicit decomposition of a CZ: in each term, each partition has at most one measurement, whose outcome is then plugged as a coefficient during the post-processing.} where the TP$\rightarrow$TN lifting is achieved by applying $a_{k}$ in the post-processing:
\begin{equation}
    \mathcal{E}^{AB}_{\text{sign}} = \Big( \sum_k a_{k} \,  \mathcal{E}^{A}_{k}(\cdot) \Big) \otimes \mathcal{E}^{B}, \quad \sum_k \mathcal{E}^{A}_{k}, \,\mathcal{E}^{B} \in \text{CPTP}
\label{equation_Mit1}
\end{equation}
with $\mathcal{E}_{k}^{A} \in \text{CPTN} \,\,\forall k$ and $|a_{k}| \leq 1 \,\forall k$. We explicitly wrote the local input of the channel with mid-circuit measurement $\mathcal{E}^A(\cdot)$ and its branches as $\mathcal{E}(\cdot) = \sum_k \mathcal{E}_k(\cdot) = \sum_k \text{Tr}(\ket{k}\bra{k} \,\cdot) \ket{k}\bra{k}$ to highlight how the coefficients $a_{k}$ do not depend on the input, but solely on the basis of the measurement. Another way of addressing the signal is by one-way ($A \rightarrow B$ or $B \rightarrow A$) or two-way ($A \leftrightarrow B$) real-time classical communication (CC). The difference between real-time CC and post-processed CC lies in the latter being only able to multiply the result of a shot by a factor. For our purposes, this is not a real difference. Let us consider Ref.~\cite{10236453}: here the gates are teleported by using a Bell pair as the entanglement source, and classically conditioned Pauli corrections to bring the signal. For the sake of simplicity, let us drop the affine combination of circuits addressing the entanglement, like we previously did, and just focus on the signal by considering a one way $A \rightarrow B$ classical communication:
\begin{equation}
    \begin{quantikz}[execute at end picture={
      \node[rotate=-90, anchor=west, font=\footnotesize]
        at ([yshift=37pt, xshift=-9pt]\tikzcdmatrixname-2-4.north) {readout};}]
    \lstick{$A$} & \meter{} & \ctrl[vertical wire=c]{1}\setwiretype{c} \slice[style={dotted, gray}]{}\\
    \lstick{$B$} & & \gate{X} & \meter{}
    \end{quantikz}
    \quad
    \mathcal{E}^{AB}_{\text{sign}} = \sum_l \mathcal{E}^{A}_{l} \otimes \mathcal{E}^{B}_{l} 
    \label{LOCC_pauli}
\end{equation}
where $\sum_l \mathcal{E}^{A}_{l}, \, \mathcal{E}^{B}_{l} \in \text{CPTP} \,\, \forall l$ and $\mathcal{E}^{A}_{l} \in \text{CPTN}  \,\, \forall l$. In this case, we can see how a single branch of $A$ conditions the channel applied to $B$. If the rest of the circuit is Clifford, we can deploy Pauli-tracking after the readout to remove the real-time CC, leading to the following:
\begin{equation}
    \mathcal{E}^{AB}_{\text{sign}} = \sum_l \mathcal{E}^{A}_{l} \otimes \Big( \sum_{j} \tilde{p}_{lj}(\cdot) \ket{j}\bra{j} \Big){}^B 
    \label{LO_Pauli}
\end{equation}
where $\tilde{p}_{lj}(\cdot) \coloneq p_{j}(\cdot) + a_{lj} \geq 0 \,\, \forall j$ and $\sum_{j} a_{lj} = 0 \,\, \forall l$. We apply $\mathcal{E}^B(\cdot) \coloneq \big( \sum_{j} p_{j}(\cdot) \ket{j}\bra{j} \big) {}^{B}$ independently from $A$, and change its probabilities in a CPTP way. In particular, if the classically conditioned Pauli would flip the state, then we just flip the probabilities in the post-processing by relabelling the outcome $j\rightarrow j \oplus 1$, ending up with $a_{lj} = l (p_{j\oplus 1} - p_{j})$. This proves the known equivalence LOCC (Pauli) \cref{LOCC_pauli} = LO + Pauli tracking \cref{LO_Pauli}. 

\subsection{Statistical overhead}
\label{statis_overh}

Let us now retrieve our full description, by reintroducing the affine combination of circuits. In practice, what we run on our classical-quantum computer is the following \cite{PhysRevLett.115.070501}:
\begin{equation}
    \mathcal{E}^{AB}_{\text{sign}} = \gamma \sum_i \text{sign}(c_i)\, p_i \, \mathcal{E}_{i,\text{sign}}^{AB} \qquad p_i \coloneq \frac{|c_i|}{\gamma} \geq 0 
\label{equation_3}
\end{equation}
where we define $\gamma \coloneq \sum_j |c_j| \geq 1$. The map $\mathcal{E}^{AB}_{i,\text{sign}} \in$ LOCC$_{\rm X}$(A,B) and X can generally be HPTN. In each shot, we sample a term $i$ with probability $p_i$, run the corresponding circuit $\mathcal{E}_{i,\text{sign}}^{AB}$ and return the measured eigenvalue of $\hat O$ multiplied by $\gamma\,\mathrm{sign}(c_i)$ and, if the term uses classical side information, by the weight $a_k$ of the recorded outcome $k$. This is the estimator of Eqs.~(8)--(9) from Ref.~\cite{PhysRevLett.115.070501}, with $\gamma$ in place of the negativity. Its average is $\Tr\big(\hat O\,\mathcal{E}^{AB}_{\mathrm{sign}}(\rho)\big)$, and, since $|a_k|\leq1$, each shot returns a value $X\in[-\gamma\lVert\hat O\rVert,\gamma\lVert\hat O\rVert]$. The mean $\bar X$ of $N$ independent shots therefore has variance
\begin{equation}
    \mathrm{Var}(\bar X)=\frac{\mathrm{Var}(X)}{N}\leq\frac{\gamma^2\lVert\hat O\rVert^2}{N},
\label{variance}
\end{equation}
and Eq.~(12) from Ref.~\cite{PhysRevLett.115.070501} points out that by Hoeffding's inequality, $N=2\gamma^2\lVert\hat O\rVert^2\ln(2/\delta)/\epsilon^2$ shots suffice to reach an additive error $\epsilon$ with probability at least $1-\delta$. Compared with running the original circuit ($\gamma=1$), the number of shots thus grows by a factor $\gamma^2$. Note that $\gamma$ scales multiplicatively with the number of cuts $\gamma = \prod_{k} \gamma_{k}$. If we assume that $\gamma$ is roughly constant across different cuts $\gamma \approx \prod_k \gamma_0 $, then $\gamma \approx \gamma_0^k$. We can now appreciate the scaling of the number of shots $N \sim O\big(\gamma_0^{2k}\big)$ required to reach the original statistical precision. Finally, the post-processing tricks presented in the previous section add no overhead beyond $\gamma$: since $|a_k|\leq1$, each shot stays within the range above, and shots weighted by $0$ still enter the average, unlike in post-selection, where discarded shots are removed and the result is rescaled,  as stated in Sec.~3 of Ref.~\cite{38mx-36k6}.

\begin{figure}
    \centering
    \includegraphics[width=1\linewidth]{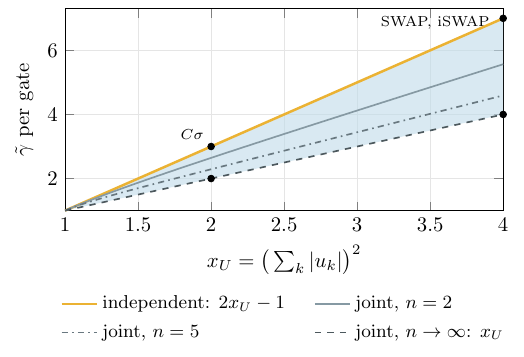}
\caption{Cost of a single two-qubit arbitrary gate-cut, computed as $\tilde{\gamma}_{\rm eff}(U) = \Big( 2\big( \sum_{k=0}^3 |u_k|\big)^{2n}-1 \Big)^{1/n}$, where $n$ is the number of cuts.}
\label{sampling_cost}
\end{figure}

It is now clear the importance of $\gamma$ in this context, and finding the optimal one is the focus of the recent literature \cite{10236453, Brenner_2025, PRXQuantum.5.040308}. Not all decompositions are optimal: for example, Ref.~\cite{10.1145/3445814.3446758} achieves $\gamma=6$ to perform an operation that was originally decomposed with $\gamma=4$. For this reason, we will call the optimal $\gamma$ for a given channel $\mathcal{E}$ as $\tilde{\gamma}(\mathcal{E}) \coloneq \text{min} \Big\{  \sum_i |c_i|:  \mathcal{E} = \sum_i c_i \mathcal{E}_i \Big\}$. Ultimately, we want to decompose both gates and states, and find some bounds on $\tilde{\gamma}$ independently from the input state. State preparation is already independent from the input, so we can choose an arbitrary one $\rho_i = \mathcal{E}_i(\ket{0}\bra{0})$, and since $\mathcal{E}_i\in$ LOCC(A,B), then $\rho_i \in$ SEP(A,B); this allows us to determine $\tilde{\gamma}(\mathcal{E})$ exactly. Channels associated to unitary gates depend on the input instead, and choosing an arbitrary one leads to an arbitrary lower bound; a good choice is to prepare their Choi state and Lemma 6 of Ref.~\cite{10236453} ensures that $\tilde{\gamma}(U) \geq \tilde{\gamma}(\rho_U)$. This will be explained in more detail in this section. In the following, we rewrite $\tilde{\gamma}(\mathcal{E})$ in terms of states, allowing us to connect it to the robustness of entanglement \cite{PhysRevA.59.141}:
\begin{equation}
\begin{split}
    \tilde{\gamma}(\rho) \coloneq min \Big\{  c_+ + c_-: \rho = c_+ \rho_+ - c_- \rho_-  \Big\} \\
    c_{\pm} \geq 0, \quad \rho_{\pm} \in \text{SEP(A,B)}
\end{split}
\label{gamma_rho}
\end{equation}
where $c_+ \coloneq \sum_{i:c_i \geq 0} c_i$ and $\, c_- \coloneq \sum_{i:c_i < 0} |c_i|$ and $\, \rho_+ \coloneq \frac{1}{c_+}\sum_{i:c_i \geq 0} c_i \rho_i$ and $\rho_- \coloneq \frac{1}{c_-}\sum_{i:c_i < 0} |c_i| \rho_i$. Since $\text{Tr}(\rho)=1$, we can isolate all the statistical overhead on the presence of a negative branch by rewriting $c_+ = 1 + c_-$, and by following Lemma 4 of Ref.~\cite{10236453} we find that $\tilde{\gamma}(\rho) = 1+2R(\rho)$ where $R(\rho)$ is the robustness of entanglement. It might be useful to recall from Appendix B.1 of Ref.~\cite{PhysRevA.59.141} that for pure states $R(\rho) = \big( \sum_i \alpha_i \big)^2 - 1$, where $\alpha_i$ are the Schmidt coefficients. Originally, $R(\rho)$ was introduced to measure the amount of noise required for an entangled state to become separable; now it can be viewed as the simulation overhead required to prepare such a state with LOCC operations. Furthermore, since any two-qubit gate acting on qubits $q_n$ and $q_m$ has the following KAK decomposition:
\begin{equation}
    U\scalebox{0.8}{$(n,m)$} = V_1\scalebox{0.8}{$(n)$} \otimes V_2\scalebox{0.8}{$(m)$} \Big( \sum_{k=0}^{3} u_k \, \sigma_k\scalebox{0.8}{$(n)$} \otimes \sigma_k\scalebox{0.8}{$(m)$}\Big)V_3\scalebox{0.8}{$(n)$} \otimes V_4\scalebox{0.8}{$(m)$} 
    \label{kak_decompos}
\end{equation}
where $u_k \in \mathbbm{C}, \,\, \sum_{k=0}^3 |u_k|^2 = 1$ and $V_i$ are unitaries and $\sigma_k \in \{I,X,Y,Z\}$, and by defining $\Delta_U \coloneq \sum_{k\neq k'} |u_k| |u_{k'}|$, Corollary 3.1 of Ref.~\cite{Schmitt2025cuttingcircuits} proves that $\tilde{\gamma}(U) = 1+2\Delta_U = \gamma(\rho_U) = 1 + 2R(\rho_U)$. We can define the number of non-zero coefficients $u_k$ as the Schmidt rank. This rank does not change under any local unitaries, and Proposition 2 of Section IV from Ref.~\cite{PhysRevA.67.052301} proves that it can only be 1, 2 or 4, for two-qubit unitaries. This rank is directly associated with the minimum number of Bell pairs needed to implement the gate (for example, in teleportation protocols), and gives a discrete estimation of the ebits it consumes.
\begin{table}[H]
\caption{Connection between Schmidt rank and ebits for the following gates}
\label{tab:schmidt}
\begin{ruledtabular}
\begin{tabular}{lccc}
Gate & Schmidt rank & Ebits & Bell pairs \\
\hline
Local & 1 & 0 & 0 \\
C$\sigma$ & 2 & 1 & 1 \\
$CR_{\sigma}(\theta)$ & 2 & $\leq$ 1 & 1\\
SWAP & 4 & 2 & 2\\
iSWAP & 4 & 2 & 2\\
Generic & $\leq$ 4 & $\leq$ 2 & $\leq$2\\
\end{tabular}
\end{ruledtabular}
\end{table}
\noindent
where C$\sigma$ is a controlled Pauli and CR$_\sigma(\theta)$ is the controlled rotation \footnote{CR$_\sigma(\pi)$ equals C$\sigma$ up to a local phase gate on the control. For a general angle, CR$_\sigma(\theta)$ is locally equivalent to the two-qubit rotation $R_{\sigma\sigma}(\theta/2)$, with $R_{\sigma \sigma}(\varphi) \coloneq \exp\big(-\mathrm{i} \frac{\varphi}{2}\, \sigma \otimes \sigma\big)$.}, both for $\sigma \in \{ X,Y,Z \}$. Since a Choi state has the same Schmidt rank as its associated gate, we can now appreciate the arbitrary choice we made previously. The statistical overhead $\gamma$ naturally takes all this into account, and Corollary 3.3 of Ref.~\cite{Schmitt2025cuttingcircuits} proves that $\tilde{\gamma}(U) \leq 7$.
\begin{table}[H]
\caption{Statistical overhead $\tilde{\gamma}$ of cutting $n$ gates.}
\label{tab:overhead}
\begin{ruledtabular}
\begin{tabular}{lcc}
Gate & Separate cut & Parallel cut \\
\hline
C$\sigma$ & $3^n$ & $2 \times 2^{n}-1$ \\
CR$_\sigma(\theta)$ & $(1+2|\sin{\theta/2}|)^n$ & $2(1+|\sin{\theta/2}|)^n-1$ \\
SWAP & $7^n$ & $2 \times 4^n - 1$ \\
iSWAP & $7^n$ & $2 \times 4^n - 1$ \\
\end{tabular}
\end{ruledtabular}
\end{table}
\noindent
Refs.~\cite{10236453,PhysRevA.109.052440, Schmitt2025cuttingcircuits} distinguish separate from parallel cuts. In the first case, each gate is cut independently from the others; in the second case, the negative branch of the decomposition is shared between the gates we cut at the same time, leading to a reduced overhead. In particular, since $\tilde{\gamma}(U) = 1+2\Delta_U = 2\big( \sum_{k=0}^3 |u_k|\big)^{2}-1$, we can generalize for any number of possibly different two-qubit gates \cite{Schmitt2025cuttingcircuits}:
\begin{equation}
    \tilde{\gamma}(U^{\otimes n} \otimes V^{\otimes m}) = 2 \Big( \sum_{k=0}^3 |u_k|\Big)^{2n} \Big( \sum_{k=0}^3 |v_k|\Big)^{2m} - 1
\label{parallel_kak}
\end{equation}
Parallel cutting proves to be optimal since it bridges the statistical overhead with the ebits cost. For example, cutting a SWAP costs as much as jointly cutting two $C\sigma$.

Remarkably, we can use teleportation-like protocols to store inside ancillary qubits the entangled state we need to decompose; this allows us to cut sequential gates with a parallel overhead by jointly preparing a $2n$-qubit entangled state and measuring on the spot the pair of ancillas needed by a specific teleported gate. Refs.~\cite{10236453, Brenner_2025, Schmitt2025cuttingcircuits} highlight how classical communication does not bring any advantage over local operations and post-processing for gate cutting: teleportation protocols will just be the starting point to design QPD techniques that leverage on ancillas to store the joint state. Note that the joint state is not required to be maximally entangling, depending on the gates we want to cut. This will be better explained in \refsect{gatecutting}. In \reffigure{sampling_cost} we draw the cost of a single two-qubit arbitrary gate-cut as $\tilde{\gamma}_{\rm eff}(U) = \big( 2\big( \sum_{k=0}^3 |u_k|\big)^{2n}-1 \big)^{1/n}$, where $n$ is the number of cuts.

\subsection{QPD use-cases and limitations} 
\label{QPD_use_cases}

Every quantum computer gives classical, random readouts; what differs between algorithms is how that readout is used, and whether they are subroutines of a bigger algorithm. In order to identify where circuit knitting (and QPD techniques in general) can be used, we distinguish between the following four categories:
\begin{enumerate}
  \item \textbf{Expectation values.} The output is the expectation value of an observable fixed in advance. For example, energies in the variational quantum eigensolver (VQE), the expected cost function in the variational loop of the quantum approximate optimization algorithm (QAOA), and observables after Hamiltonian simulation. Circuit knitting reproduces these quantities exactly, at a sampling overhead of $\gamma^2$ per cut, as written in \cref{variance}.

  \item \textbf{Samples whose answers can be checked classically.} The output is a single bitstring, or a candidate that is then processed and verified classically. For example, Shor's period finding, Grover search, the best bitstring found by QAOA, and sample-based quantum diagonalization. The sampling overhead is $\gamma$, and the probability that the right outcome appears follows from \cref{equation_3}:
    \begin{equation}
    P_{\text{cut}}(x) = \sum_i \frac{|c_i|}{\gamma} P_i(x) \geq \frac{P_{\text{un-cut}}(x)}{\gamma}
    \end{equation}

  \item \textbf{Samples from the exact output distribution.} The output must be a faithful sample of the circuit's distribution, which cannot be checked efficiently. For example, random-circuit sampling, generative models such as quantum circuit Born machines, or samples used as proposals in Monte Carlo methods. Circuit knitting only gives approximate samples by reconstructing the distribution or its marginals, and this is efficient only when the distribution is concentrated on few outcomes.
  
  \item \textbf{Quantum outputs.} The output is a quantum state passed to  a subsequent quantum algorithm. Circuit knitting cannot produce such outputs, since it only reconstructs statistics.
\end{enumerate}
The algorithms cited above are just a random subset of the existing ones. For more algorithms, we refer to the online collection \cite{QuantumAlgorithmZoo}. 

QPD is a technique that trades classical with quantum resources by increasing the statistical overhead and implementing operations that would not be allowed otherwise. Since we already introduced it in the previous sections to describe circuit knitting, it is worth mentioning that, by using Lemma~2 of Ref.~\cite{PhysRevA.88.022318}, we can generalize \cref{equation_1} to describe $\mathcal{E}^{AB}_{\text{sign}} \in \text{HP}$. An example is the transposition of a possibly entangled qubit, which we can decompose with $\gamma=2$ as:
\begin{equation}
\rho^{T} = \frac{1}{2} \Big(\rho+X\rho X-Y\rho Y+Z\rho Z \Big)
\label{transpose_eq}
\end{equation}
The decomposition is optimal, since the statistical overhead is equal to its diamond norm. Furthermore, Section 4.3 of Ref.~\cite{https://doi.org/10.3929/ethz-b-000727956} mentions noise inversion, entanglement detection, universal-NOT gate (UNOT) and quantum cloning, and Ref.~\cite{Ray_2026} digs into QPD for imaginary time evolution. Besides the QPD of the non-physical cloning map mentioned above, which reproduces exact copies only for a promised set of input states, wire cutting offers a simple way to broadcast a state to several regions of a circuit, both in space and in time: since the measurement outcome is classical, it can be used to prepare the corresponding states at several locations, at no additional sampling overhead. Each copy then reproduces the single-copy statistics of the input state exactly, but the correlations between the copies are fixed by the chosen decomposition rather than by the physics of the state. This approach is therefore only suitable when they never interact or enter a joint observable. When the correlations between the copies themselves matter, for instance to access two-point correlation functions~\cite{Buscemi_2014}, one should instead use virtual broadcasting maps, such as the canonical broadcasting map~\cite{PhysRevLett.132.110203}, or variants with reduced simulation cost~\cite{Yao_2024,2vkt-tsbj}.

\section{Algorithmic insight}
Many algorithms of practical interest contain multi-controlled arbitrary gates (MCU). However, providing an optimal decomposition for such gates is quite difficult, and the only attempt we found \cite{Ufrecht2023cuttingmulticontrol} derives an upper bound of $\gamma=6$ for a single MCZ(4.5 for CCZ). In this section, we present a way to decompose a block of MCU gates with a specific structure in such a way that we only need to cut a single CZ or CP($\theta$), which we know how to optimally decompose. 

\subsection{ZXH formalism}

Like in the previous section, it is best to first define the mathematical structure and then work on it. Since all the proofs will be provided in the ZXH formalism \cite{vandewetering2020zxcalculusworkingquantumcomputer}, we will present the ZXH perspective. A common misconception the usual circuit picture leads to is distinguishing controls from targets. The only things that matter are the controls, the basis, and the phase. Let us start, as in the previous section, with the usual $CX$:
\begin{equation}
CX = \ket{0}\bra{0} \otimes I + \ket{1}\bra{1} \otimes X = I \otimes \ket{+}\bra{+} + Z \otimes \ket{-}\bra{-}
\label{control_x}
\end{equation}
We notice how applying $X$ on the ``target" depending on the Z-basis state of the ``control'' is equivalent to applying $Z$ on the ``control" depending on the X-basis state of the ``target". The only difference between the qubits labeled as target and control is the basis. We can prove this by noticing that $CX(0;1) = H(1).CZ(0;1).H(1)$, and by no coincidence $CZ$ is usually drawn symmetrically. Let us write a Z-controlled $CCU(0,1;2)$, with $U(2)$ a $2\times 2$ arbitrary unitary $ U = V D V^{\dagger}$, diagonalized by another local unitary $V(2)$. We know that: 

\begin{equation}
D =
\begin{pmatrix}
e^{i\theta_1} & 0 \\
0 & e^{i\theta_2}
\end{pmatrix}
= e^{i\theta_1}
\begin{pmatrix}
1 & 0 \\
0 & e^{i(\theta_2-\theta_1)}
\end{pmatrix}
\label{CCD}
\end{equation}
Since $D(2)$ is only applied when the controls are in $\ket{11}$, it is clear that $CCD(0,1;2) = CP_1(0;1).CCP_2(0,1;2)$, where the controlled phases are:
\begin{equation}
P_1 = 
\begin{pmatrix}
1 & 0 \\
0 & e^{i\theta_1}
\end{pmatrix}
\quad \text{and} \quad
P_2 = 
\begin{pmatrix}
1 & 0 \\
0 & e^{i(\theta_2-\theta_1)}
\end{pmatrix}
\label{CD1CCD2}
\end{equation}
This equivalence is immediate in the ZXH formalism, as explained below. 

In the ZXH formalism, we can represent a $2^m\times 2^n$ matrix whose entries are all equal to 1, except $\ket{11..1}\bra{1..11}$ which equals $e^{i\theta}$, as a square with a label $\theta$, acting on $n$ input wires and $m$ output wires:
\begin{equation}
\begin{tikzpicture}
	\begin{pgfonlayer}{nodelayer}
		\node [style=hbox] (0) at (-7, 3) {$\theta$};
		\node [style=none] (1) at (-6, 3.5) {};
		\node [style=none] (2) at (-6, 2.5) {};
		\node [style=none] (3) at (-8, 2.5) {};
		\node [style=none] (4) at (-8, 3.5) {};
		\node [style=none] (5) at (-5.75, 3) {$m$};
		\node [style=none] (6) at (-8.25, 3) {$n$};
        \node [style=dot] (7)  at (-7.8, 2.8) {};
        \node [style=dot] (8)  at (-7.8, 3)   {};
        \node [style=dot] (9)  at (-7.8, 3.2) {};
        \node [style=dot] (10) at (-6.2, 2.8) {};
        \node [style=dot] (11) at (-6.2, 3)   {};
        \node [style=dot] (12) at (-6.2, 3.2) {};
	\end{pgfonlayer}
	\begin{pgfonlayer}{edgelayer}
		\draw [bend left] (0) to (1.center);
		\draw [bend right] (0) to (2.center);
		\draw [bend left] (0) to (3.center);
		\draw [bend right] (0) to (4.center);
	\end{pgfonlayer}
\end{tikzpicture} \quad = \hspace{-1.2cm}\sum_{a_1,..,a_n,b_1,..,b_m\in\{0,1\}} \hspace{-1.2cm} e^{i\theta \,(\prod_{j=1}^n a_j \prod_{k=1}^m b_k)} \ket{b_1,..,b_m}\bra{a_1,..,a_n}
\label{H_box}
\end{equation}
If we fix $n=m=1$ and $\theta=\pi$, we retrieve the $H$ gate. For convenience, we will drop the label when $\theta=\pi$. When $m(\text{or }n)=0$, this operation will give a phase $\theta$ when all the inputs(or outputs) are in the state $\ket{1}$: this is one of the two ingredients we will use to build a MCU.
The second ingredient is the Z and X eigenstate copy, defined as a circle with 1 input wire and 2 output wires.
\begin{equation}
\begin{split}
\begin{tikzpicture}
	\begin{pgfonlayer}{nodelayer}
		\node [style=Z dot] (0) at (-2, 1) {};
		\node [style=none] (2) at (-3, 1) {};
		\node [style=none] (6) at (-1, 0.5) {};
		\node [style=none] (7) at (-1, 1.5) {};
	\end{pgfonlayer}
	\begin{pgfonlayer}{edgelayer}
		\draw (2.center) to (0);
		\draw [bend left] (0) to (7.center);
		\draw [bend right] (0) to (6.center);
	\end{pgfonlayer}
\end{tikzpicture} & \quad \ket{0} \rightarrow \ket{00}, \, \ket{1} \rightarrow \ket{11}\\
\begin{tikzpicture}
	\begin{pgfonlayer}{nodelayer}
		\node [style=X dot] (1) at (-2, -1) {};
		\node [style=none] (3) at (-3, -1) {};
		\node [style=none] (4) at (-1, -0.5) {};
		\node [style=none] (5) at (-1, -1.5) {};
	\end{pgfonlayer}
	\begin{pgfonlayer}{edgelayer}
		\draw (3.center) to (1);
		\draw [bend left] (1) to (4.center);
		\draw [bend right] (1) to (5.center);
	\end{pgfonlayer}
\end{tikzpicture} & \quad \ket{+} \rightarrow \ket{++}, \, \ket{-} \rightarrow \ket{--}
\end{split}
\end{equation}
We can now appreciate the following:
\begin{equation}
\begin{split}
\begin{tikzpicture}
	\begin{pgfonlayer}{nodelayer}
		\node [style=Z dot] (0) at (0, 0) {};
		\node [style=none] (1) at (-1, 0) {};
		\node [style=none] (2) at (1, 0) {};
		\node [style=hbox] (3) at (1, -1) {};
		\node [style=Z dot] (4) at (0, -2) {};
		\node [style=none] (5) at (1, -2) {};
		\node [style=none] (6) at (-1, -2) {};
	\end{pgfonlayer}
	\begin{pgfonlayer}{edgelayer}
		\draw (1.center) to (0);
		\draw (0) to (2.center);
		\draw [bend left=15] (0) to (3);
		\draw [bend right=15] (4) to (3);
		\draw (5.center) to (4);
		\draw (4) to (6.center);
	\end{pgfonlayer}
\end{tikzpicture} &= CZ(0;1) \quad \begin{tikzpicture}
	\begin{pgfonlayer}{nodelayer}
		\node [style=Z dot] (0) at (0, 0) {};
		\node [style=none] (1) at (-2, 0) {};
		\node [style=none] (2) at (2, 0) {};
		\node [style=hbox] (3) at (1, -1) {};
		\node [style=Z dot] (4) at (0, -2) {};
		\node [style=none] (5) at (2, -2) {};
		\node [style=none] (6) at (-2, -2) {};
		\node [style=hbox] (7) at (-1, -2) {};
		\node [style=hbox] (8) at (1, -2) {};
	\end{pgfonlayer}
	\begin{pgfonlayer}{edgelayer}
		\draw (1.center) to (0);
		\draw (0) to (2.center);
		\draw [bend left=15] (0) to (3);
		\draw [bend right=15] (4) to (3);
		\draw (5.center) to (4);
		\draw (4) to (6.center);
	\end{pgfonlayer}
\end{tikzpicture} = CX(0;1) \\
& \begin{tikzpicture}
	\begin{pgfonlayer}{nodelayer}
		\node [style=Z dot] (0) at (0, 0) {};
		\node [style=none] (1) at (-2, 0) {};
		\node [style=none] (2) at (2, 0) {};
		\node [style=hbox] (3) at (1, -0.75) {};
		\node [style=Z dot] (4) at (0, -1.25) {};
		\node [style=none] (5) at (2, -1.25) {};
		\node [style=none] (6) at (-2, -1.25) {};
		\node [style=hbox] (7) at (-1, 0) {};
		\node [style=hbox] (8) at (1, 0) {};
		\node [style=none] (9) at (-2, 1) {};
		\node [style=none] (10) at (2, 1) {};
		\node [style=Z dot] (11) at (0, 1) {};
	\end{pgfonlayer}
	\begin{pgfonlayer}{edgelayer}
		\draw (1.center) to (0);
		\draw (0) to (2.center);
		\draw [bend left=15] (0) to (3);
		\draw [bend right=15] (4) to (3);
		\draw (5.center) to (4);
		\draw (4) to (6.center);
		\draw (9.center) to (11);
		\draw (11) to (10.center);
		\draw (11) to (3);
	\end{pgfonlayer}
\end{tikzpicture} = CCX(0,2;1)
\label{ZXH_CCX}
\end{split}
\end{equation}
In particular, each horizontal wire corresponds to a qubit, and we send its Z-eigenstate copy to a square which, upon consuming such states, applies a phase $\theta=\pi$ to the state $\ket{11..1}$. The natural way to write $CCD(0,1;2)$ from \cref{CCD} highlights the structure we found in \cref{CD1CCD2} spontaneously:
\begin{equation}
\begin{tikzpicture}
	\begin{pgfonlayer}{nodelayer}
		\node [style=Z dot] (0) at (0, -0.5) {};
		\node [style=none] (1) at (-1.75, -0.5) {};
		\node [style=none] (2) at (1.75, -0.5) {};
		\node [style=hbox] (3) at (1, 0.25) {};
		\node [style=Z dot] (4) at (0, -1.5) {};
		\node [style=none] (5) at (1.75, -1.5) {};
		\node [style=none] (6) at (-1.75, -1.5) {};
		\node [style=none] (9) at (-1.75, 1) {};
		\node [style=none] (10) at (1.75, 1) {};
		\node [style=Z dot] (11) at (0, 1) {};
		\node [style=hbox] (12) at (-1, 0.25) {};
		\node [style=none] (13) at (2, 0.5) {\scriptsize{$\theta_2$-$\theta_1$}};
		\node [style=none] (14) at (-1.5, 0.5) {\scriptsize{$\theta_1$}};
	\end{pgfonlayer}
	\begin{pgfonlayer}{edgelayer}
		\draw (1.center) to (0);
		\draw (0) to (2.center);
		\draw [bend right=15] (0) to (3);
		\draw [bend right=15] (4) to (3);
		\draw (5.center) to (4);
		\draw (4) to (6.center);
		\draw (9.center) to (11);
		\draw (11) to (10.center);
		\draw [bend left=15] (11) to (3);
		\draw [bend left=15] (12) to (11);
		\draw [bend right=15] (12) to (0);
	\end{pgfonlayer}
\end{tikzpicture} = CCD(0,1;2) 
\label{ZXH_CCD}
\end{equation}
As such, we can define any multi-control multi-target arbitrary gate as a sequence of multi-control phase gates in some bases. For example, a SWAP (and thus any MCSWAP) can be written as a series of control phases. Changing the basis generally requires multi-qubit gates, which can still be represented as multi-control phase gates in other basis. In the simple case of a multi-control Toffoli (MCX), we only need 1-qubit Hadamards  to diagonalize it in the Z-basis.

\subsection{Optimal decomposition of MCU blocks}
\label{alg_MCU}

\begin{figure*}
    \centering
    \begin{subfigure}{0.45\textwidth}
    \centering
    \includegraphics[width=0.8\linewidth]{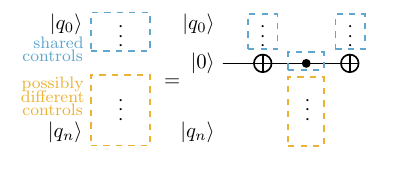}
    \caption{Extending Lemma 7.11 of Ref.~\cite{Barenco_1995}}
    \label{circ_2}
    \end{subfigure}
    \begin{subfigure}{0.45\textwidth}
    \centering
    \includegraphics[width=0.65\linewidth]{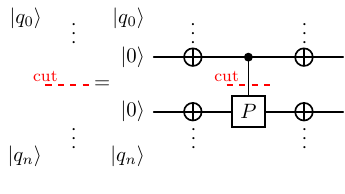}
\caption{When all the controls are shared.}
\label{circ_3}
    \end{subfigure}
    \vspace{0.2cm}

    \begin{subfigure}{1\textwidth}
    \centering
    \includegraphics[width=0.9\linewidth]{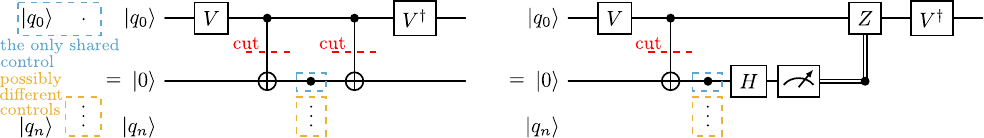}
    \caption{If we set only one qubit as shared, we can trade off a quantum with a classical (Pauli trackable) channel.}
    \label{circ_4}
    \end{subfigure}
    \vspace{0.cm}

    \begin{subfigure}{1\textwidth}
    \centering
    \includegraphics[width=0.55\linewidth]{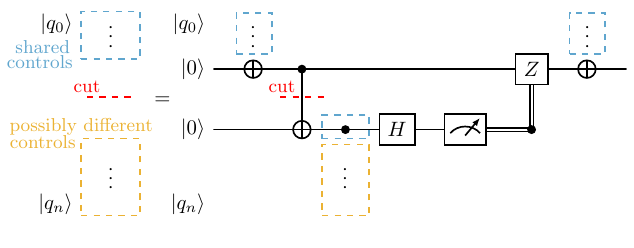}
    \caption{Using first \reffigure{circ_2} to divide the two partitions, then \reffigure{circ_4} to write the control in the Z-basis of the ancilla as one CX and a classical channel.}
    \label{circ_1}
    \end{subfigure}
    
\caption{Templates to reduce cutting blocks of MCU gates into cutting a single two-qubit gate.}
\label{templates}
\end{figure*}

In the following, we provide templates to rewrite a block of MCU gates for cutting purposes; the proofs will be written in \refappendix{ZX_proofs} using the ZXH formalism.
For all templates, we divide such a block into two partitions to be as general as possible:
\begin{enumerate}
    \item shared controls: all the gates in the block share exactly the same control qubits in the same basis.
    \item possibly different controls: each gate in the block is not required to share with any other gate neither the qubits involved nor their basis.
\end{enumerate}

We first extend Lemma 7.11 of Ref.~\cite{Barenco_1995} in \reffigure{circ_2}. The ancilla set in $\ket{0}$ divides the two partitions; on the left of the equation the block spans from $\ket{q_0}$ to $\ket{q_n}$, while on the right we can write the shared controls as two MCX (the controls are diagonalized by local unitaries we are not drawing for clarity) and a block of phase gates with possibly different controls below the ancilla. The depth increases by the two MCX, the gate arity decreases since the shared controls are written as independent gates, and just one ancilla is used. The definition of below and above the ancilla is conventional, since the only detail that matters is that the shared controls partition is written as two MCX, and the other one is kept as a block of phases. It is worth noting that if the latter still shares the controls (i.e. the original block shared all the controls and represented a single phase gate) we can apply the same template with the inverted orientation and achieve \reffigure{circ_3}. If we set only one qubit in the shared controls partition of \reffigure{circ_2}, the two MCX are reduced to simple CX \reffigure{circ_4}, and we can trade off a quantum with a classical (Pauli trackable) channel, since the second CX has the only purpose of bringing up the Z phase. We can always apply this last template to the partition of possibly different controls of \reffigure{circ_2}, since they all share a Z-basis control on the ancilla; by doing so, we reduce the task of cutting a block of multi-controlled arbitrary gates to a single CZ cut with a classically conditioned $Z$ \reffigure{circ_1}.

\subsection{Compilation overhead}
\label{compilation_sect}

\begin{figure*}
    \centering
    \includegraphics[width=1\linewidth]{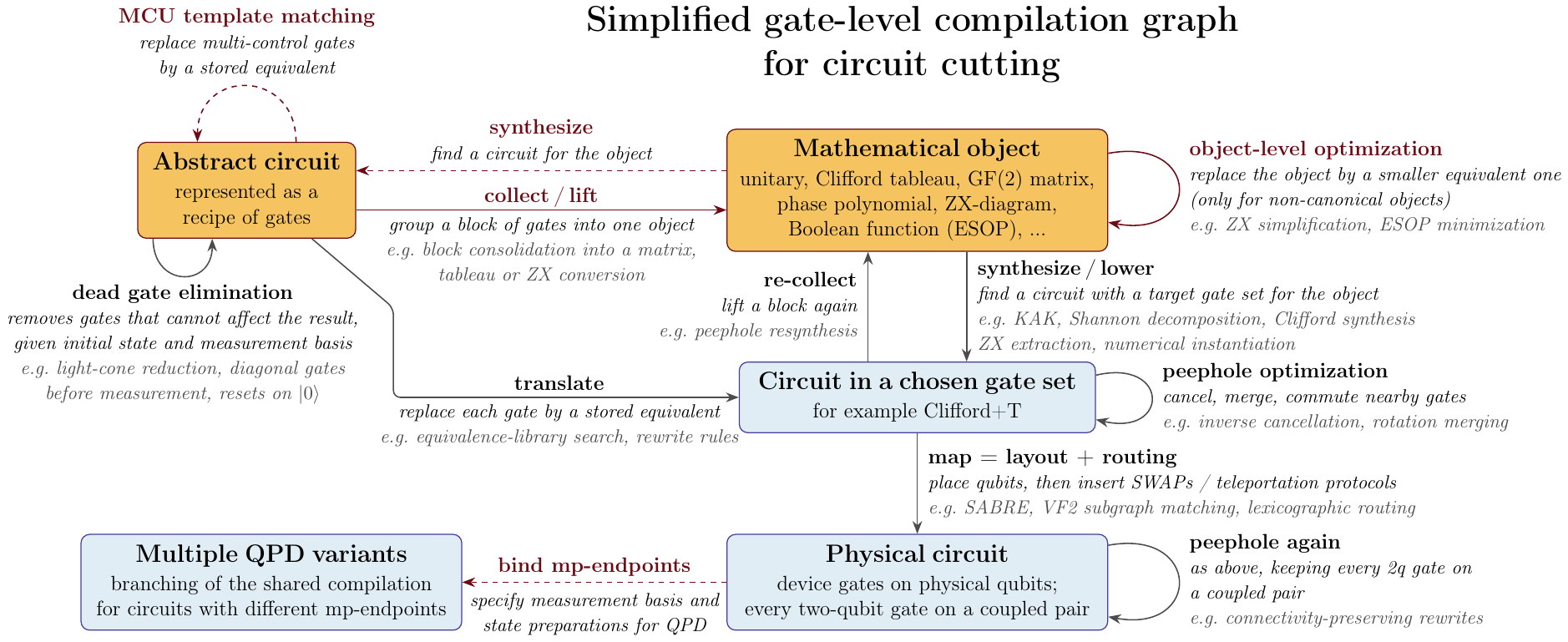}
\caption{To keep the picture focused on our purposes, we omit pulse optimizations, scheduling, analysis, optimal partitioning, classical reconstruction and the likes. We depict as boxes the different circuit representations, and as arrows the reversible or irreversible functions the compilers call. We draw with dotted borders the techniques that -- to our knowledge -- have yet to be implemented in current compilers. We draw in {\color{objFG}{\textbf{red}}} the functions that are important for circuit cutting and we highlight in {\color{objBG}{\textbf{yellow}}} the representations that are involved the most in the circuit optimization process for cutting purposes.}
\label{compilation_pipeline}
\end{figure*}

Another parameter - other than $\gamma$ - was later highlighted by Ref.~\cite{PRXQuantum.5.040308}. For every cut, we need to compile multiple different circuits: since compilation time for serious pipelines is non-negligible, it is important to jointly optimize $\gamma$ and the amount of different circuits $m$. However, we argue and later give evidence that since the differences between circuits are -- most of the time -- a mid-circuit measurement basis and/or a state preparation, they can all be compiled as a single circuit, with those differences implemented in what we call \textit{bind mp-endpoints} in \reffigure{compilation_pipeline}. Binding the exponential amount of endpoints takes negligible time compared to the rest of just a single compilation, in a realistic scenario. For the remaining techniques, where some circuits $\mathcal{E}_i$ do not even have mid-circuit measurements and differ among each other by local Clifford gates, it is possible to use a single parametric template to share part of the compilation, up to the point where it becomes crucial to specify them for optimization purposes. For this reason, we prefer first to explain in which layer of the compilation stack circuit cutting should be placed. In \refsect{alg_MCU} we highlighted how using MCU template substitution is important to reduce the amount of cuts required by an arbitrary algorithm; additionally, we could look into the mathematical structure of different gates in order to merge them, decompose them jointly (as written in \cref{parallel_kak}), and re-order them to optimize the scheduling of entanglement factories \footnote{Entanglement factories are important when jointly cutting sequential wires or gates, as explained in \refsect{techniques_section}.}. In \reffigure{compilation_pipeline} we depict as boxes the different circuit representations, and as arrows the reversible or irreversible functions the compilers call. We can appreciate how circuit optimizations for cutting purposes lie in the first level, where the circuit has no device constraints yet. We argue that the mp-endpoints template can be kept through pulse level optimizations as well, but since we have no expertise in that area we will implement a working script that reaches up to the \textit{Physical circuit} representation. It is worth noting that in most cases, dead gate eliminations only affect areas close to a measurement or preparation endpoint, so they should be delayed after the endpoint binding step. 

For the working script, we consider a simple wire cut, as explained in Ref.~\cite{Peng_2020} and \refsect{techniques_section}. The original circuit is cut into two fragments with names \textit{upstream} and \textit{downstream}. In the upstream fragment, we have measurements endpoints; in the downstream fragment, we have state preparation endpoints. The operators we need to measure are $\{ X,Y,Z,I\}$, each bringing two eigenstates. Since $\text{Tr}(Z\rho) = P_0 - P_1$ and $\text{Tr}(I\rho) = P_0 + P_1$, we only need to measure three observables $\{X,Z,Y\}$ and use the eigenstates of $Z$ for $I$. Therefore, we benchmark the template compilation with just 2 circuits (the two fragments) and 9 mp-bindings against the original 9 compilations. Commercial classical computers like our laptop are not perfect machines for time benchmarks \cite{10.1145/2807591.2807644, chen2016robustbenchmarkingnoisyenvironments}, since the entire operating system is running in the background. In particular, timings are not independent draws from a bell curve: they are skewed, and they drift. In addition, a machine can go through periods, even lasting seconds, in which everything runs slower. For this reason, results are obtained after several randomized rounds of executions and by discarding the first round, since the OS can warm-up processes to improve performance. Instead of the usual mean and standard deviation, we decided to compute the median with an interval of confidence of $95\%$ \footnote{roughly equivalent to $\pm2\sigma$ for bell-shaped errors}. For all the following, we adopt the convention in which an arbitrary number $0.035^{+(y)}_{-(z)}$ represents the interval $\big[(35-z)\times 10^{-3}, (35+y)\times 10^{-3}\big]$. Although the cut is simple, we added qubits and entangling gates to both fragments in order to increase compilation time and reduce OS jittering effects. Typical times for this experiment are within the millisecond range, which is a suitable regime, far from the microsecond precision of the Python \texttt{process\_time} clock deployed. Additionally, we force the process to run on one thread by specifying \texttt{os.environ["RAYON\_NUM\_THREADS"] = "1"}, as per Qiskit official documentation. Our x86$\_$64 laptop runs Red Hat Enterprise Linux 10.1, and we use \texttt{Python 3.12.12} and \texttt{Qiskit 2.6.2}. We deploy optimization level 3, ballasts of 6 qubits and depth=300 per fragment, 100 round of executions, we first report three probabilities. These probabilities are meant to be a chain of sanity checks: exact vs all-to-all connectivity tests the cutting arithmetic against the uncut version; all-to-all connectivity vs line connectivity tests the routing of compiler; line connectivity vs line$|$template tests the binding with line connectivity. Every simulation is noise-free, so we expect them to be compatible with each other. In \reftable{tab:prob} we find the results meet the expectations.
\begin{table}[H]
\caption{Probability check of the different simulations.}
\label{tab:prob}
\begin{ruledtabular}
\begin{tabular}{lccc}
 & all-to-all & line & line$|$template \\
\hline
max$|P-P_{exact}|$ & $4.2$e-16 & $2.1$e-14 & $2.1$e-14 \\
\end{tabular}
\end{ruledtabular}
\end{table}
\noindent
The values are $4.2\times10^{-16}$ and $2.1\times10^{-14}$ which are compatible to zero up to computer rounding. 64-bit arithmetic carries about 16 significant digits, and every gate the simulator applies adds a little rounding. Since the fragments of the all-to-all connectivity version are short, their error remains close to $10^{-16}$. However, the ones with connectivity constraints contain about 14k two-qubit gates each, so the rounding accumulates to $10^{-14}$.
Furthermore, we check the ratio of upstream and downstream fragments compilation time between line and line$|$template; since we used the same compiler seed, we expect it to be compatible with 1. In \reftable{tab:time_bench} we find them compatible, so we group the results from both simulations to compute the median times with better accuracy.
\begin{table}[H]
\caption{Median time benchmarks}
\label{tab:time_bench}
\begin{ruledtabular}
\begin{tabular}{lcc}
 & ratio & time \\
\hline
Upstream & $1.004^{+(6)}_{-(5)}$ & $431^{+(12)}_{-(12)}$ms  \\
Downstream & $1.004^{+(3)}_{-(5)}$ & $485^{+(17)}_{-(11)}$ms  \\
\end{tabular}
\end{ruledtabular}
\end{table}
\noindent
The median binding time is $9.5^{+(19)}_{-(5)}$ms, and the overall speedup is $\times 4.21^{+(3)}_{-(3)}$. This speedup is associated with a reduction from 9 to 2 fragments and an increase from 0 to 9 bindings. It is important to note that the amount of fragments compiled with this technique scales as $n+1$ cuts, and the overhead from the exponential number of different circuits is moved from fragment compilation to binding, which consumes several orders of magnitude less resources in real-case scenarios.

The code for these benchmarks is available in Ref.~\cite{bacci2026code}.

\section{Techniques}
\label{techniques_section}

\begin{figure}
    \centering
    \includegraphics[width=1\linewidth]{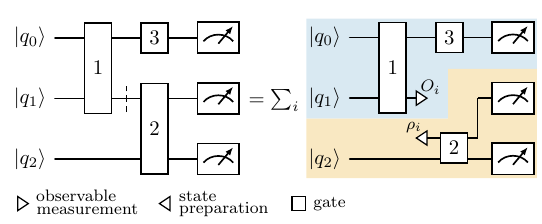}
\caption{Partitioning the dashed wire implies adding an ancillary qubit. The parent circuit has 3 qubits, while the two children subcircuits have 2 qubits each. The summation implies that we need several different shots to reconstruct the original circuit, as dictated by \reftable{tab:Peng}.}
\label{knitting}
\end{figure}

Knitting (or cutting) methods preserve the state by deploying measurements and state initializations to replace a circuit wire, as depicted in \reffigure{knitting}, or by providing a decomposition of the channel, loosely called decomposition of a gate. In particular, it is more appropriate to call \textit{cutting} the action of deciding where to replace a wire or a gate, and \textit{knitting} the whole process which involves the following classical post-processing. In this article, we will use \textit{wire cutting} to refer to those techniques that cut a wire, \textit{gate cutting} to refer to those techniques that cut a gate, \textit{time cutting} to refer to those techniques that copy the state of some qubits by acting as a buffer, \textit{space cutting} to refer to those techniques that cut a circuit into independent subcirtuits. In this article, we explain the state-of-the-art wire and gate cutting techniques, regardless of their purpose. 

Let us decompose the directed graph depiction of a 1-qubit wire, as per the original article Ref.~\cite{Peng_2020}:
\begin{equation}
\begin{tikzpicture}
  \node (u) at (0,0) [circle, fill, inner sep=1.5pt, label=above:$u$] {};
  \node (v) at (1.5,0) [circle, fill, inner sep=1.5pt, label=above:$v$] {};

  \coordinate (u_shift) at ($(u)+(0.2,0)$);
  \coordinate (v_shift) at ($(v)+(-0.15,0)$);

  \draw[line width=1.0, -{Stealth}] (u_shift) -- (v_shift);

  \node at (3.0,0) {$= \hspace{0.3cm}\sum_{i=1}^{8} c_i$};


  \node (u) at (3.0+1.2+0,0) [circle, fill, inner sep=1.5pt, label=above:$u$] {};

  \draw[line width=1] (3.0+1.2+1.0,-0.4) -- (3.0+1.2+1.0+0.69,0) -- (3.0+1.2+1.0,0.4) -- cycle;
  \node at (3.0+1.2+1.25,0) {$O_{i}$};

    \coordinate (u_shift) at ($(u)+(0.2,0)$);
    \coordinate (arr_u_shift) at ($(3.0+1.2+1.0-0.15,0)$);

    \draw[line width=1.0, -{Stealth}] (u_shift) -- (arr_u_shift);

  \node (v) at (3.0+1.2+1.9+0.69+0.95,0) [circle, fill, inner sep=1.5pt, label=above:$v$] {};

  \draw[line width=1] (3.0+1.2+1.9+0.69,-0.4) -- (3.0+1.2+1.9,0) -- (3.0+1.2+1.9+0.69,0.4) -- cycle;
  \node at (3.0+1.2+2.35,0) {$\rho_{i}$};

  \coordinate (arr_v_shift) at ($(3.0+1.2+1.9+0.69+0.15,0)$);

  \coordinate (v_shift) at ($(v)-(0.15,0)$);

  \draw[line width=1.0, -{Stealth}] (arr_v_shift) -- (v_shift);

\end{tikzpicture}
\end{equation}
In this syntax, the triangles pointed left are initialized states, while the triangles pointed right are measurements. In particular, since any $2\times 2$ matrix $A$ can be decomposed as a superposition of the orthonormal set of Pauli matrices $\{ I,X,Y,Z \} / \sqrt{2}$, it follows that:
\begin{equation}
 A = \frac{1}{2} \Big(\text{Tr}(AI)I + \text{Tr}(AX)X + \text{Tr}(AY)Y + \text{Tr}(AZ)Z \Big)
 \label{Peng_cut_1}
\end{equation}
If we identify $O_{i}$ with the 4 Pauli matrices and $\rho_{ij}$ the associated eigenstates, then we have 8 different possibilities, as written in \reftable{tab:Peng}, and the qubit $A$ can be written as 
\begin{equation}
    A = \sum_{i=1}^{4} \sum_{j=1}^{2} c_{ij} \text{Tr}(AO_{ij})\rho_{ij}
\end{equation}

\begin{figure*}[tp]
    \centering
    \begin{subfigure}{0.9\textwidth}
    \includegraphics[width=1\linewidth]{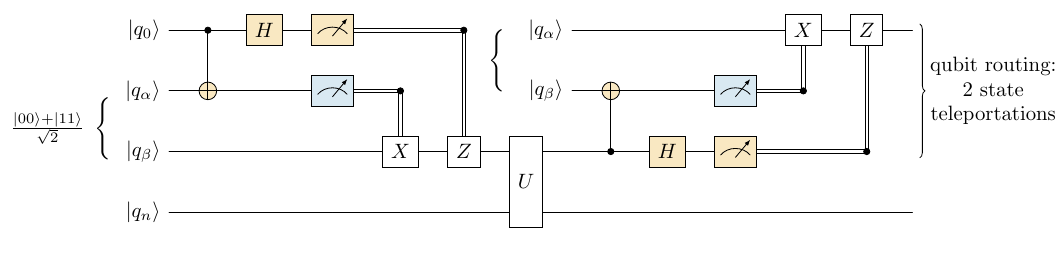}
    \caption{teleporting a qubit + $U$ + teleporting it back}
    \label{state_telep}
    \end{subfigure}
    \vspace{0.3cm}

    \begin{subfigure}{1\textwidth}
    \includegraphics[width=0.9\linewidth]{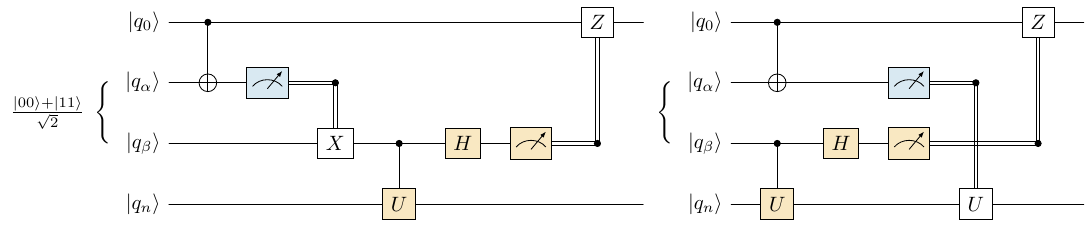}
    \caption{(left) $CU$ gate teleportation ($\forall U$). (right) Optimized $CU$ gate teleportation ($\forall U \mid U^{2}=\mathbbm{1}$)}
    \label{teleportation_comparison_3}
    \end{subfigure}
\caption{Comparison between (a) teleporting a qubit and applying an arbitrary controlled unitary gate $U$, and (b) teleporting the entire $CU$ protocol with mid-circuit measurements.}
\label{teleportation_comparison}
\end{figure*}

\noindent
This protocol can be implemented by first measuring $O_{ij}$, and then initializing $\rho_{ij}$.
\begin{table}[H]
\caption{QPD factors of Ref.~\cite{Peng_2020}}
\label{tab:Peng}
\begin{ruledtabular}
\begin{tabular}{lcc|lcc}
$O_{i1}$ & $\rho_{i1}$ & $c_{i1}$ & $O_{i2}$ & $\rho_{i2}$ & $c_{i2}$ \\
\hline
$I$ & $|0\rangle\langle0|$ & $+1/2$ & $I$ & $|1\rangle\langle1|$ & $+1/2$ \\
$X$ & $|+\rangle\langle+|$ & $+1/2$ & $X$ & $|-\rangle\langle-|$ & $-1/2$ \\
$Y$ & $|+i\rangle\langle+i|$ & $+1/2$ & $Y$ & $|-i\rangle\langle-i|$ & $-1/2$ \\
$Z$ & $|0\rangle\langle0|$ & $+1/2$ & $Z$ & $|1\rangle\langle1|$ & $-1/2$ \\
\end{tabular}
\end{ruledtabular}
\end{table}
In the following, we present the current state-of-the-art techniques for gate and wire cutting: they all reach statistical optimality.

\subsection{Gate cutting}
\label{gatecutting}

We start by presenting gate cutting techniques, since wire cutting ones benefit from classical communication. 
Over the years, multiple gate cutting techniques have been presented \cite{10236453, Schmitt2025cuttingcircuits, Mitarai_2021, PhysRevA.109.052440}, and the few attempts of cutting MCU gates directly \cite{Ufrecht2023cuttingmulticontrol} highlighted the need to focus on two-qubit gates only \footnote{This is not a limitation at all, since we can always rewrite MCU gates as demonstrated in \refsect{alg_MCU}}. Additionally, as mentioned in \refsect{statis_overh}, jointly cutting gates reduces the statistical overhead. For gates in the same time slice, this can be done without any ancillas, whereas jointly cutting gates at different positions in the circuit relies on (virtual) gate teleportation, which stores an entangled resource state in ancillary qubits. In \reffigure{teleportation_comparison} we compare state and gate teleportation. In \refappendix{appendix_1}, we prove the well known \reffigure{teleportation_comparison_3} (left) \cite{PhysRevA.62.052317}, and its variant in \reffigure{teleportation_comparison_3} (right). The protocol is, however, restricted to controlled gates, i.e.\ to operator Schmidt rank 2. Gates with Schmidt rank 4 require at least two Bell pairs, consistent with the four ancillas per gate of Ref.~\cite{Schmitt2025cuttingcircuits}; alternatively, one can teleport one qubit to the other partition, apply the gate locally, and teleport it back, as in \reffigure{state_telep}, consuming two Bell pairs one after the other. The optimal overhead of cutting $n$ gates in parallel is given by the QPD of a specific entangled state we can store in a number of ancillas equal to $2n\log_2(r)$, where $r$ is the Schmidt rank (introduced in \refsect{statis_overh}); this implies $2n$ ancillas for rank 2, and $4n$ ancillas for rank 4. This allows us to prepare all the ancillas at the same time to realize that state, and implement possibly sequential gates by measuring each time just a single pair of qubits. Note that, under certain hardware constraints, it might be more feasible to serially recycle the same block of ancillas instead of preparing all of them in parallel. As a side note, modular architectures might benefit from two-qubit gate teleportation as well, and the same circuit partitioning algorithm can be used to decide when to decompose and when to physically realize the entangled pairs required by the protocol; for this purpose, it is useful to introduce entanglement factories, an equivalent of magic state factories. 
\begin{figure*}
    \centering
    \includegraphics[width=0.9\linewidth]{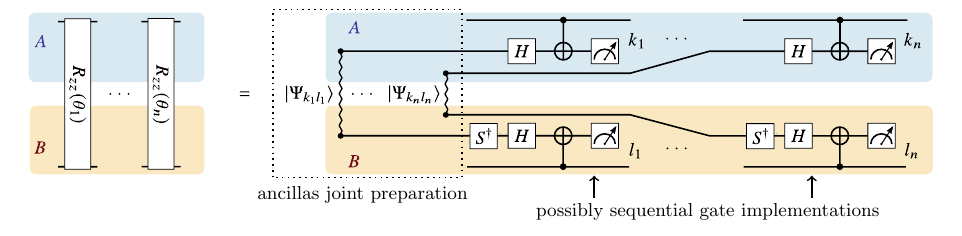}
\caption{Figure adapted from Ref.~\cite{PhysRevA.109.052440}, available on ArXiv, depicting a parallel cutting protocol for two-qubit $R_{zz}(\theta)$ without classical communication; the classical bits from mid-circuit measurements are used in the post-processing.}
\label{ufrecht_fig}
\end{figure*}
As stated in \cref{equation_3}, the decomposition leads to branches $\mathcal{E}^{AB}_{i,\text{sign}} \in$ LOCC$_{\rm X}$(A,B):
\begin{equation}
    \mathcal{E}^{AB}_{\text{sign}} = \gamma \sum_i \text{sign}(c_i)\, p_i \, \mathcal{E}_{i,\text{sign}}^{AB} \qquad p_i \coloneq \frac{|c_i|}{\gamma} \geq 0
\label{equation_3_1}
\end{equation}
with $\gamma \coloneq \sum_j |c_j| \geq 1$. However, since classical communication does not decrease the statistical overhead of gate-cuts, we focus on $\mathcal{E}^{AB}_{i,\text{sign}} \in$ LO$_{\rm X}$(A,B) with X $\in \text{HP}_{\leq 1}$. In the following, we describe two different optimal protocols: 
\begin{itemize}
    \item Refs.~\cite{PhysRevA.109.052440, Schmitt2025cuttingcircuits, 10236453} use ancillas to jointly cut potentially sequential gates.
    \item Refs.~\cite{PhysRevA.109.052440,Mitarai_2021} do not use any ancillas. This method is useful when no ancillas are available, but it might increase the compilation time, since some branches present 1-qubit Clifford operations, and others mid-circuit measurement. We argue that template compilation is still feasible, but we did not check up to what extent, especially since mid-circuit Cliffords might need to be specified in the middle of the compilation for some optimization techniques.
\end{itemize}

We first present Ref.~\cite{PhysRevA.109.052440}, which jointly cuts controlled rotations \footnote{the paper presents $R_{zz}(\theta)$; note that every $R_{\sigma \sigma}(\theta)$ can be mapped one into another by just applying local unitaries.} (Schmidt rank 2) without classical communication by preparing the following state on the ancillas of partition A and B. The protocol is drawn in \reffigure{ufrecht_fig}.
\begin{equation}
\begin{split}
    \ket{\psi} \coloneq \ket{\psi_{k_1l_1\dots k_nl_n}} &= \sum_{j\in\{0,1\}^n} c_j \ket{j_1\dots j_n}_A\ket{j_n\dots j_1}_B \\
    &\coloneq \sum_{j=0}^{2^n-1} c_j \ket{\varphi_j}\ket{\varphi_j'}
\end{split}
\end{equation}
where $\ket{\psi_{k_sl_s}}$ is the state of one ancilla pair among $s=1,\dots,n$ different ones, and $k_s$ is the upstream measurement outcome while $l_s$ is the downstream one. The coefficient $c_j = \prod_{s=1}^n \tilde{c}_{j_s}$ is specified as:
\begin{equation}
    \tilde{c}_{j_s} = 
\begin{cases} 
  \cos(\theta_s/2) & \text{for } j_s = 0 \\
  (-1)^{k_s+l_s}\sin(\theta_s/2) & \text{for } j_s = 1 
\end{cases}
\end{equation}
where $\theta_s$ are the possibly different angles of each controlled rotation we are cutting. We can set $k_s+l_s=0$ during execution and account for the real outcome during post-processing. As explained in section II.A of Ref.~\cite{PhysRevA.109.052440}, it is not possible to physically implement this protocol for non-Clifford gates, even if we physically realize the state, unless we allow for suboptimal statistical overhead; it is possible to implement it for Clifford gates if we allow LOCC Pauli corrections, and it collapses to the method described in Ref.~\cite{10236453}. It is always possible to realize it virtually, and we need to write its associated density matrix QPD in order to virtually implement it:
\begin{equation}
    \ket{\psi}\bra{\psi} = \sum_{j=0}^{2^n-1} c_j^2 \ket{\varphi_j}\bra{\varphi_j}\otimes\ket{\varphi'_j}\bra{\varphi'_j} + 2\sum_{i>j}c_i c_j (\sigma_{ij}^+ - \sigma_{ij}^-)
\end{equation}
Appendix A of Ref.~\cite{PhysRevA.109.052440} gives two possible constructions of the states written above, depending on whether we allow for ancillas or not. The version with ancillas has $\alpha=3$, and the ancilla-free one has $\alpha=4$:
\begin{equation}
    \begin{split}
    \sigma^{\pm}_{ij} &= \frac{1}{\alpha}\sum_{r=1}^\alpha\ket{\xi^{\pm}_{rij}}\bra{\xi^{\pm}_{rij}}\otimes \ket{\tau_{rij}}\bra{\tau_{rij}}\\
    &\ket{\xi^{\pm}_{rij}} = \frac{1}{\sqrt{2}} \big(\ket{\varphi_i} \pm  e^{i2\pi r/\alpha}\ket{\varphi_j}\big) \quad \\
    & \ket{\tau_{rij}} = \frac{1}{\sqrt{2}} \big(\ket{\varphi'_i} + e^{-i2\pi r/\alpha}\ket{\varphi'_j}\big)
    \end{split}
\label{A6-A8}
\end{equation}
The ancilla-free version does not allow us to jointly cut sequential gates, since it works for gates on the same time slices. Appendix C of Ref.~\cite{PhysRevA.109.052440} explains the details of this construction. This version for one cut (refer to Eq.(C16) for $n=1$ and odd $\nu_{ij}$) is equivalent to Figure 2 of Ref.~\cite{Mitarai_2021}; note that the angle in that paper is by definition half the one presented here. This technique does not cover Figure 1(b) of Ref.~\cite{Mitarai_2021}, where they decompose non-local non-destructive measurement.

\begin{figure*}
    \centering
    \includegraphics[width=0.7\linewidth]{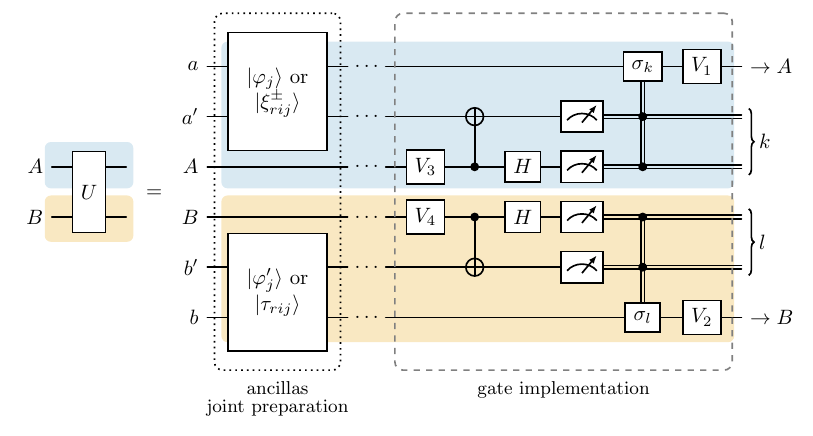}
\caption{Cutting a single two-qubit arbitrary gate through Ref.~\cite{Schmitt2025cuttingcircuits}, without classical communication between partitions; the classical bits from mid-circuit measurements are used in the post-processing. A and B are the input data qubits, while (a,a') and (b',b) are the ancillas used to cut one gate.}
\label{schmitt_fig}
\end{figure*}

We now adapt in this formalism the black box setting from section 6 of Ref.~\cite{Schmitt2025cuttingcircuits}, which extends the previous technique to arbitrary two-qubit gates, at the cost of two additional ancillas. The amount of ancillas is optimal for gates with Schmidt rank 4; for gates with Schmidt rank 2, it is suggested to use the previous protocol. In \reffigure{schmitt_fig} we draw just one cut for clarity. This technique is meant to be optimal for several joint cuts; for cutting a single KAK-like unitary \footnote{Look into Theorem 5.1 of Ref.~\cite{Schmitt2025cuttingcircuits}. This construction applies for n-qubit gates on the same time slice.}, it is suggested to use the circuit written in Appendix A of Ref.~\cite{Schmitt2025cuttingcircuits}, since it requires only two ancillas. In the black box setting, each gate is first written in its KAK form already introduced in \cref{kak_decompos}; we change the index label to match the previous cutting technique:
\begin{equation}
\begin{split}
    &U^{(s)} = \big(V^{(s)}_1\otimes V^{(s)}_2\big)\, W^{(s)} \big(V^{(s)}_3\otimes V^{(s)}_4\big)\\
    &W^{(s)} = \sum_{j=0}^{3} u^{(s)}_j\, \sigma_j\otimes\sigma_j
\end{split}
\end{equation}
with $\sum_j |u^{(s)}_j|^2=1$ and $u^{(s)}_j=|u^{(s)}_j|e^{i\phi^{(s)}_j}$. The local unitaries $V^{(s)}_i$ are applied directly, and only the interactions $W^{(s)}$ are cut. For each gate $s=1,\dots,n$, each partition prepares a local Bell pair $\ket{\phi_0}=(\ket{00}+\ket{11})/\sqrt2$, on the ancillas $(a_s,a'_s)$ in $A$ and $(b'_s,b_s)$ in $B$, i.e.\ four ancillas per gate. The protocol implements on the ancillas the Choi state of the interactions $W^{(s)}$:
\begin{equation}
\begin{split}
    \ket{\psi} \coloneq \ket{\psi_{k_1l_1\dots k_nl_n}} &= \hspace{-0.4cm} \sum_{j\in\{0,1,2,3\}^n} \hspace{-0.5cm} c_{j}\, \ket{\Phi_{j_1}\dots\Phi_{j_n}}_A\,\ket{\Phi_{j_1}\dots\Phi_{j_n}}_B \\
    &\coloneq \sum_{\mathbf j=0}^{4^n-1} c_{j}\,\ket{\varphi_{j}}\ket{\varphi'_{j}}
\end{split}
\end{equation}
where the strings of Bell states, orthonormal for different $j$, are:
\begin{equation}
\begin{split}
    &\ket{\varphi_{j}} = \bigotimes_{s=1}^n (\sigma_{j_s}\otimes\mathbbm{1})\ket{\phi_0}_{a_s a'_s},
    \\
    &\ket{\varphi'_{j}} = \bigotimes_{s=1}^n e^{i\phi^{(s)}_{j_s}}(\mathbbm{1}\otimes\sigma_{j_s})\ket{\phi_0}_{b'_s b_s}
\end{split}
\end{equation}
For $n=1$ this is the Choi state of Eqs.~(66)--(70) of Ref.~\cite{Schmitt2025cuttingcircuits}. The coefficient $c_{\mathbf j}=\prod_{s=1}^n\tilde c_{j_s}$ is specified as
\begin{equation}
\begin{split}
    \tilde c_{j_s}=&f(k_s,j_s)\,f(l_s,j_s)\,|u^{(s)}_{j_s}|,
    \\
    &f(x,j)=\begin{cases}+1 & \text{if } \sigma_x\sigma_j=\sigma_j\sigma_x\\ -1 & \text{otherwise}\end{cases}
\end{split}
\end{equation}
where $k_s,l_s\in\{0,1,2,3\}$ are the outcomes of the Bell measurements on $(a'_s,A_s)$ and $(B_s,b'_s)$, performed when the $s$-th gate is consumed. As before, the state is prepared with all signs $+1$,
and the actual outcomes are accounted for during post-processing, and we cannot physically realize it for non-Clifford gates. Since $\ket{\psi}$ is again in Schmidt form with real coefficients, its density matrix admits the same type of QPD:
\begin{equation}
    \ket{\psi}\bra{\psi} = \sum_{j} c_{j}^2\, \ket{\varphi_{j}}\bra{\varphi_{j}}\otimes\ket{\varphi'_{j}}\bra{\varphi'_{j}} + 2\sum_{i>j} c_{i}c_{j}\big(\sigma^+_{ij}-\sigma^-_{ij}\big)
\label{schmitt_lat_eq}
\end{equation}
with $\sigma^\pm_{ij}$ built as in \cref{A6-A8}, now from superpositions of two Bell-state strings. When gate $s$ is due, each partition performs a Bell measurement between its data qubit and the unused half of its ancilla pair, $(a'_s,A_s)$ and $(B_s,b'_s)$, with outcomes $k_s$ and $l_s$. The state of the data qubits is thereby teleported onto $(a_s,b_s)$, with $W^{(s)}$ applied, and each partition corrects locally with $\sigma_{k_s}$ on $a_s$ (respectively $\sigma_{l_s}$ on $b_s$) before applying the last gates of the KAK decomposition $V^{(s)}_1\otimes V^{(s)}_2$. Operationally, in \cref{schmitt_lat_eq} the diagonal terms $c_j^2$ need no post-processed correction (we set all signs as +1 during execution) since every $f(x,j)$ appears twice, while each shot of a cross term $c_i c_j$ is weighted by $\prod_{s:\,i_s\neq j_s} f(k_s,i_s)f(k_s,j_s)f(l_s,i_s)f(l_s,j_s)$.

\subsection{Wire cutting}
In a gate cut, each side has its own quantum input and output, and the classical message only selects between two of Bob's operations. A $\pm 1$ weight on Alice's outcome reproduces that choice in post-processing at no cost. A wire has to move a whole qubit to a side with no input of its own, and without communication that can only be imitated with signed preparations, at extra cost. Without classical communication, the original technique from Peng et al. shown in \refsect{techniques_section} is optimal with $\gamma=\tilde{\gamma}=4$. If we allow $\mathcal{E}^{AB}_{i,\text{sign}} \in$ LOCC$_{\rm X}$(A,B) with X $\in \text{HP}_{\leq 1}$, the optimal cost is $\tilde{\gamma}=3$, since the Choi state of a wire is a Bell pair between Alice's reference copy and Bob's output. Like for gate cutting techniques, we can cut wires in parallel, for an optimal cost of $\tilde{\gamma}= 2^{n+1}-1$ \cite{Brenner_2025}. As explained in section 3 of Ref.~\cite{Brenner_2025}, cutting a wire can be translated into the gate cutting formalism as in the following:
\begin{equation}
\begin{quantikz}
  &&
\end{quantikz}
=
\begin{quantikz}[align equals at=1.5]
&\gategroup[2,steps=4,style={dotted,draw=black,thick,rounded corners,inner xsep=3pt,inner ysep=0.2cm},label style={label position=right,anchor=east,xshift=1.25cm, yshift=-0.1cm}]{{$\mathcal{I}_{A\rightarrow B}$}}&\wire[r][1]["\textstyle A"{above,pos=0.5}]{q}& \gate[2]{\Phi} & \meter{} \\
  &\setwiretype{n}&\lstick{\ket{0}} & \wire[r][1]["\textstyle B"{above,pos=0.3}]{q}\setwiretype{q}&&
\end{quantikz}
\end{equation}
where $\Phi$ acts as the identity $\mathcal{I}_{A\rightarrow B}$ when the system $A$ is traced out. Therefore, we can write $\mathcal{I}_{A\to B}(\rho)=\mathrm{Tr}_A\Big[\Phi\big(\rho_A\otimes\ket{0}\bra{0}_B\big)\Phi^\dagger\Big]$, and any unitary that achieves it, such as two CX or a SWAP, works. Cutting such gates costs more than cutting the wire itself, since they are unitaries that work regardless of the input. $\mathcal{I}_{A\to B}$ is non-unitary, and its Choi state requires only one reference copy for $A$; for these reasons, we can appreciate a separation between LO$_{\rm X}$ and LOCC$_{\rm X}$, in agreement with the last remark of section 7 (Open questions) of Ref.~\cite{Schmitt2025cuttingcircuits}. 

The protocol presented in Ref.~\cite{Brenner_2025} consists in using the QPD of a Bell pair from Lemma 5 of Ref.~\cite{10236453} in the state teleportation, drawn in the first half of \reffigure{state_telep}. This method can be parallelized for sequential joint wire cutting by using ancillas to store the entanglement. In particular, Lemma 5 borrows the formalism from Eq. (B.1-B.5) from Ref.~\cite{PhysRevA.59.141}, where it is presented the following optimal QPD of the density matrix of a state with Schmidt coefficients $\alpha_i$:
\begin{equation}
\begin{split}
    \rho = a^+ \rho^+ - a^-\rho^-, \qquad & a^+= 1+  R(\rho), \quad a^-=R(\rho)  \\
    \rho^- = \frac{1}{R}\sum_{i\neq j} \alpha_i \alpha_j \ket{ij} \bra{ij} &, \qquad \rho^+ = \frac{1}{1+R}\big(\rho + R \rho^-\big) 
\end{split}
\label{QPD_Bell_pair}
\end{equation}
We can tailor it to a Bell pair, which has the Schmidt coefficients $\alpha_1=\alpha_2=1/\sqrt{2}$ and $R(\rho)=1$:
\begin{equation}
\begin{split}
    \rho^- = \frac{1}{2}\Big(&\ket{01}\bra{01} + \ket{10}\bra{10} \Big) 
    \\
    \rho^+ = \frac{1}{4}\Big(&\ket{++}\bra{++} + \ket{--}\bra{--} 
    \\
    &+\ket{i,-i}\bra{i,-i} +\ket{-i,i}\bra{-i,i} \Big)
\end{split}
\end{equation}
The protocol then implements the state teleportation, and the only thing that crosses the partition is the Pauli-trackable classical channel. Overall, this method requires three qubits per teleportation. In the case of a single cut, only one needs to be an ancilla; in the case of joint cutting, we need to jointly prepare the Bell pairs, implying one ancilla per cut per partition: the data qubits are then teleported on ancillas. For multiple cuts, the state that needs to be prepared can be written in the following form:
\begin{equation}
\begin{split}
    \ket{\psi}&=\frac{1}{2^{n/2}}\sum_{j\in\{0,1\}^n}\ket{j_1 \dots j_n}_A\ket{j_n \dots j_1}_B \\
    &\coloneq \frac{1}{2^{n/2}}\sum_{j=0}^{2^n-1} \ket{\varphi_j}\ket{\varphi'_j}
\end{split}
\end{equation}
which is the protocol from Ref.~\cite{PhysRevA.109.052440}, with every $\theta_s=\pi/2$, since $\cos(\pi/4)\ket{00} + \sin(\pi/4)\ket{11}$ is a Bell pair. This equation is already a Schmidt decomposition. The associated density matrix is:
\begin{equation}
    \ket{\psi}\bra{\psi}=2^n\rho^+-(2^n-1)\rho^-
\end{equation}
This method has a natural connection with Ref.~\cite{PhysRevA.109.052440}, and both are optimal:
\begin{equation}
\begin{split}
    &a_+\rho_+= \frac{1}{2^n} \sum_j \,\ket{\varphi_j\varphi'_j}\bra{\varphi_j\varphi'_j}+\frac{1}{2^{n-1}}\sum_{i>j}\,\sigma^+_{ij}\\
    &a_-\rho_-=\frac{1}{2^{n-1}}\sum_{i>j}\,\sigma^-_{ij}
\end{split}
\end{equation}
Since these constructions are general, one can retrieve everything needed to implement the protocol.

Ref.~\cite{PRXQuantum.5.040308} presents a way to jointly cut wires on the same time slice without ancillas. The method they develop additionally reduces the number of different branches by selecting mutually unbiased bases (MUBs) for the mp-endpoints. As discussed in \refsect{compilation_sect}, since the binding can be decoupled from the bulk of compilation, we feel it is not of the utmost importance, especially since we have not estimated the time the computer spends building the right bases. MUBs are still important to reach statistical cost optimality for this particular ancilla-free scenario. In particular, they decompose the n-qubit identity channel in Theorem 3 as:
\begin{equation}
\begin{split}
    \text{Id}^{\otimes n}(\rho) = \sum_{i=1}^{2^n} \sum_{j\in\{0,1\}^n} \hspace{-0.2cm}\text{Tr}\big[U_i \ket{j_1\dots j_n} \bra{j_1 \dots j_n} U_i^\dagger \rho \big] \\
    U_i \ket{j_1 \dots j_n} \bra{j_1 \dots j_n} U_i^\dagger \\
    - (2^n -1) \hspace{-0.2cm}\sum_{j\in \{0,1\}^n}\hspace{-0.2cm} \text{Tr}\big[ \ket{j_1 \dots j_n} \bra{j_1 \dots j_n}\, \rho \big] \rho'_{j_1 \dots j_n}
\end{split}
\end{equation}
where the prepared state $\rho'_{j_1 \dots j_n}$ is defined as:
\begin{equation}
    \rho'_{j_1 \dots j_n} = \hspace{-0.2cm}\sum_{k\in \{0,1\}^n} \frac{1}{2^n-1}(1-\delta_{j_1 \dots j_n,k}) \ket{k_1 \dots k_n} \bra{k_1 \dots k_n}
\end{equation}
The classical wire communicates one-way the state $\ket{j_1 \dots j_n}$; this operation is Pauli trackable. The algorithm to find the mutually unbiased basis $U_i$ is written in section 2, Algorithm 1 of Ref.~\cite{PRXQuantum.5.040308}.

\newpage

\section{Conclusions and future directions}

Circuit knitting is a technique that trades classical with quantum resources: as such, it suffers an intrinsic exponential cost in the number of cuts performed. This is not a limitation that constrains it to the NISQ era, but rather highlights the need to use it as little as possible. The current literature focused on reducing the cost per cut, and state-of-the-art techniques reach the theoretical optimal cost for two-qubit gates. The main result of this work goes in a parallel direction, by reducing the number of cuts that need to be performed. It achieves such a goal by providing templates to rewrite multiple arbitrary multi-qubit gates in such a way that only few two-qubit gates need to be cut. This suggests the importance of a compilation step that looks at the mathematical structure of the circuit and rewrites it in a cut-friendly way. We also showed, and demonstrated with benchmarks, how the differences of the circuits generated by QPD allow the usage of template binding: the compilation is performed once, independently of the number of cuts, and only the inexpensive binding step scales with the number of circuits. On the theoretical side, we showed that classical side information is what makes signaling maps accessible without classical communication: products of local CPTN maps suffice to decompose every Hermitian-preserving map, and such terms are only needed on the partition that sends information across the cut. Finally, we reviewed state-of-the-art gate and wire cutting techniques with optimal sampling overhead, highlighting the importance of joint cutting. We conclude with directions we consider important for the field:

\begin{enumerate}

\item Approximate QPD, introduced in Ref.~\cite{Piveteau_2022}, trades an approximation error for a reduction of the sampling overhead $\gamma$. The paper focuses on QPD as an error mitigation technique by decomposing the ideal (noise-free) quantum circuit into an affine combination of noisy ones. To the best of our knowledge, this trade-off has not yet been studied for circuit knitting.

\item After the introduction of new templates for blocks of MCU gates in \refsect{alg_MCU}, in \refsect{compilation_sect} we discuss the benefits of circuit re-ordering and gate merging for cutting purposes. Not only have these techniques to be implemented yet, but current cut-finder algorithms such as the one in Qiskit \cite{qiskit-addon-cutting} limit the circuit to two-qubit gates, defeating the whole purpose of MCU cut reduction techniques. These techniques are of great significance. For example, all cuts required in Figure 1 of Ref.~\cite{10374226} would be reduced to just one cut, realizing they all share the same controls on the upstream fragment, and so Figure 3a and 3b of Ref.~\cite{fröhler2026scalablecircuitcuttingframework}.

\item In \refsect{compilation_sect} we implemented parameterized compilation for mp-endpoints until the \textit{Physical circuit} representation of \reffigure{compilation_pipeline}. To our knowledge, this is not yet supported by standard compilers, and we argue that the binding could even be delayed until after pulse-level optimizations.

\item Cut-finding algorithms have not yet addressed the interplay between circuit knitting and modular architectures discussed in \refsect{introduction}, e.g.\ reducing the connections between different partitions and deciding which entangled pairs to decompose and which to physically realize.

\item As mentioned in \refsect{QPD_use_cases}, wire cutting techniques can be used to broadcast states in a correlated way to several regions of a circuit, at no additional statistical cost. The usefulness of this idea in practical algorithms remains to be studied.
    
\end{enumerate}

\section*{Acknowledgements}

We thank Tim Achenbach for the useful discussions on quantum information theory and for providing us \refappendix{QIT_proof}. We thank Anthropic for the release of Claude Opus 5.5, which supported the last part of our research. In particular, we used it to find related papers, speed up the process of learning and bridging nomenclature gaps with literature outside of our field, extract information from the Github repositories of Qiskit and other compilers, and double check our proofs. We acknowledge the financial support of the Research Council of Finland through the Finnish Quantum Flagship project.

\section*{Data availability}
The code that supports the findings of this article is openly available~\cite{bacci2026code}.

\appendix

\section{Proofs of section II.A}
\label{QIT_proof}
We will briefly recapitulate the insights about hierarchies of classes of operations.
For a local channel on a bipartite system we write $\set{E} \in \{\set{E}^A \otimes \set{E}^B \, | \, \set{E}^A \in \mbox{CPTP}_A \, , \set{E}^B \in \mbox{CPTP}_B \}$.
The most general way to describe quantum operations is to consider quantum instruments as done in Ref.~\cite{38mx-36k6}.
An instrument $\Phi = (\phi_i)_{i=1}^n$ is composed of operations $\phi_i$, which are completely positive, trace non-increasing maps, whose sum is a channel $\sum_{i=1}^n \phi_i =  \set{E} \in \mbox{CPTP}$. In addition to the usual quantum operations, it keeps track of the classical information collected during mid-circuit measurements.
However, summing over all outcomes traces out the classical side information, and we necessarily end up with completely positive trace preserving (CPTP) maps.
Since $\set{E}^A$ and $\set{E}^B$ are local channels respectively, they can also be understood as a sum of instrument outcomes, which is exactly what was done in Ref.~\cite{38mx-36k6}. So, even though we have omitted quantum instruments in our description so far, we are still talking about the same sets.

During post-processing, we can use such information to re-weight each shot $\sum_{i=1}^n a_i\phi_i$. If we bound those coefficients $a_i \in [0,1]$, we end up with a CPTN map. If we bound $|a_i| \leq 1$, we lose complete positiveness too and fall into HP$_{\leq 1}$. As the following lemma shows, non-negative weights already suffice for every HP map to admit a decomposition; negative weights do not
enlarge this set, but can reduce the sampling overhead $\gamma$. As the local CPTN maps are made of local instruments here, it should be emphasized that a TN map might be signaling, but in itself does not allow for adaptive operations if the measurement result is not communicated in real time.
Hence, we end up with the set $\{\set{E}^A \otimes \set{E}^B \, | \, \set{E}^A \in \mbox{CPTN}_A \, , \set{E}^B \in \mbox{CPTN}_B\}$. \Cref{lemma_1_app_A} shows that taking the affine span of this set yields the full vector space of HP maps on a bipartite system as it was already - slightly differently - observed in Proposition 2 of Ref.~\cite{38mx-36k6}. \Cref{prop:one-way} shows that it is not necessary for both channels to be CPTN, and we can lift the trace preservation just from the signaling channel.

\begin{lemma}
\label{lemma_1_app_A}
    Every hermitian preserving (HP) map on a bipartite system can be written as an affine combination of local completely positive trace non-increasing (CPTN) maps. This is a reformulation of the second part of Prop.~2 of Ref.~\cite{38mx-36k6}, whose proof likewise only uses CPTN maps. Contrasted with Lemma~1 of Ref.~\cite{PhysRevA.88.022318}, where the affine hull of products of local channels yields exactly the non-signaling maps, it shows that relaxing trace preservation of the local terms is what makes signaling maps accessible.
\end{lemma}
\begin{proof}
    The claim follows upon showing:
    \begin{equation}
    \begin{split}
        \mbox{HP}_{AB}&=\{\set{E}: \set{L}(\set{H_A} \otimes \set{H}_B) \rightarrow \set{L}(\set{H_A} \otimes \set{H}_B) \, | \, \set{E}(\rho^\dagger)=\set{E}(\rho)^\dagger \} \\
        &= \mbox{aff}\{\set{E}^A \otimes \set{E}^B \, | \, \set{E}^A \in \mbox{CPTN}_A, \, \set{E}^B \in \mbox{CPTN}_B \}
    \end{split}
    \end{equation}
    The inclusion from right to left is clear. The crucial difference to the set of local CPTP maps is that the 0 element is a CPTN map and hence in the affine hull. This is why the affine hull coincides with the linear span:
    On the one hand, affine combinations are linear. On the other hand, let $N$ be the sum of coefficients from some $\Phi$ out of the span. Since 0 is in the affine hull, we can 'pad' with coefficients and trick the normalization.
    \begin{equation}
        \Phi = \sum_j \beta_j \set{E}^{AB}_j = \sum_j \beta_j \set{E}^{AB}_j + (1-N)0^{AB},
    \end{equation}
    which is an affine combination of operators $\set{E}^{AB}$ that are of product form. This shows that the affine hull equals the linear span. It remains to show that the linear span coincides with the vector space of hermitian preserving operators.

    The inclusion
    \begin{equation}
        \mbox{HP}_{AB} \supset\mbox{span}\{\set{E}^A \otimes \set{E}^B \, | \, \set{E}^A \in \mbox{CPTN}_A, \, \set{E}^B \in \mbox{CPTN}_B \}
    \end{equation}
    holds by construction. For the other direction, take any $\Phi \in \mbox{HP}_{AB}$ and consider its Choi operator $J_\Phi$, which is hermitian because $\Phi$ is hermitian preserving.
    The real vector space of Hermitian operators on $(\set{H}_A^{\mathrm{out}}\otimes\set{H}_A^{\mathrm{in}}) \otimes (\set{H}_B^{\mathrm{out}}\otimes\set{H}_B^{\mathrm{in}}) $ is spanned by tensor products of positive semidefinite operators.
    Consequently,
    \begin{equation}
        J_\Phi = \sum_j c_j X_j^A\otimes X_j^B \, ,
    \end{equation}
    where $c_j\in\mathbb{R}$ and $ X_j^A,X_j^B\geq 0 $. 
    Let $d_A, d_B$ be the dimensions of the respective local spaces $\set{H}_A,\set{H}_B$ and $\lambda_{\max}(X)$ be the largest eigenvalue of an operator $X$.
    We can then define the scaling factors
    \begin{equation}
        a_j^A = d_A^2\,\lambda_{\max}(X_j^A), \qquad a_j^B = d_B^2\,\lambda_{\max}(X_j^B) \, .
    \end{equation} 
    Then
    \begin{equation}
        \operatorname{Tr}_{\mathrm{out}} \left( \frac{X_j^A}{a_j^A} \right) \le I, \quad \operatorname{Tr}_{\mathrm{out}}\left( \frac{X_j^B}{a_j^B} \right) \le I \, ,
    \end{equation}
    so that $ X_j^A/a_j^A =J_{\Lambda_j^A}$ and $ X_j^B/a_j^B =J_{\Lambda_j^B}$ are Choi operators of local CPTN maps $ \Lambda_j^A $ and $ \Lambda_j^B $, respectively.
    Absorbing the scaling factors into the coefficients yields
    \begin{equation}
        J_\Phi = \sum_j \Tilde c_j \, J_{\Lambda_j^A} \otimes J_{\Lambda_j^B} \, .
    \end{equation} 
    Using
    \begin{equation}
        J_{\Lambda_j^A\otimes\Lambda_j^B} = J_{\Lambda_j^A} \otimes J_{\Lambda_j^B},
    \end{equation}
    we obtain \begin{equation} 
        \Phi = \sum_j \Tilde c_j \, (\Lambda_j^A\otimes\Lambda_j^B), 
    \end{equation} proving that $\Phi$ belongs to the span of local CPTN maps.
\end{proof}
Note that above proof could have been done using any finite number of parties. It was just that the notation is more convenient for the bipartite case. We thus get the following corollary.
\begin{cor}
    Every hermitian preserving map on a finite multipartite system can be written as an affine combination of local CPTN maps.
\end{cor}

Recall that $\set{E}\in\mbox{CPTP}_{AB}$ does not signal from $B$ to $A$ if $\operatorname{Tr}_B[\set{E}(X)]=\Phi(\operatorname{Tr}_B[X])$ for some channel $\Phi\in\mbox{CPTP}_A$, i.e.\ if the output marginal on $A$ depends only on the input marginal on $A$. The following proposition shows that classical side information is only needed on the partition that sends information across the cut.

\begin{proposition}
\label{prop:one-way}
A map $\set{E}\in\mbox{CPTP}_{AB}$ does not signal from $B$ to $A$ if and only if it is an affine combination of products $\set{E}^A\otimes\set{E}^B$ with $\set{E}^A\in\mbox{CPTN}_A$ and $\set{E}^B\in\mbox{CPTP}_B$.
\end{proposition}
\begin{proof}
    Let $\set{E} = \sum_i c_i \set{E}_i^A \otimes \set{E}_i^B$ be a completely positive and trace preserving map with affine decomposition into $\set{E}_i \in \mbox{CPTN}_A$ and $\set{E}_i ^B \in \mbox{CPTP}_B$ for all $i$.
    Thus,
    \begin{equation}
        \Tr_B[\set{E}(a \otimes b)]=\sum_i c_i \set{E}_i^A(a) \Tr[b] \eqqcolon \Phi(a)\Tr[b] \, ,
    \end{equation}
    which must be CPTP as $\set{E}$ is CPTP. This coincides with the definition of nonsignaling, proving the 'if' statement. Note that above expression is invariant under affine combinations of product states, that is, all states.

    For the converse direction let $\set{E} \in \mbox{CPTP}_{AB}$ be nonsignaling from B to  A. By \Cref{lemma_1_app_A} - as $\mbox{CPTP}_{AB} \subset \mbox{HP}_{AB}$ - we can write $\set{E} = \sum_i c_i \set{E}_i^A \otimes \set{E}_i^B$ with $c_i \in \mathds{R}$ such that $\sum_i c_i = 1$ and local CPTN maps $\set{E}_i^A, \, \set{E}_i^B$ for all $i$.
    For simplicity, we just look at product arguments, e.g.\ product states, for now: $X = a \otimes b$, which do not need to be states.

    By assumption, $\set{E}$ is nonsignaling and hence
    \begin{equation}
        \Tr_B[\set{E}(a \otimes b)] = \sum_i c_i \set{E}_i^A(a) \Tr[\set{E}_i^B(b)] 
        =\Phi(a)\Tr[b] \, ,
    \end{equation}
    whereas the last equation follows from the nonsignaling constraint.
    we can understand $\Tr[\set{E}_i^B(b)]$ as an effect operation as $\set{E}_i^B \in \mbox{CPTN}_B \, \forall i$.
    we can therefore define effects $e_i^B$ for all $i$ via
    \begin{equation}
        \Tr[e_i^B  b] = \Tr[\set{E}_i^B(b)] = \langle\mathds{1}_B, \set{E}_i^B(b)\rangle = \langle (\set{E}_i^B)^\dagger \mathds{1}_B,b\rangle = \langle e_i^B, b \rangle 
    \end{equation}
    which clearly exist. We can then complete $\set{E}_i^B$ to a channel $\Tilde{\set{E}}_i^B$ for some density matrix $\Tilde \varrho_B$ via
    \begin{equation}
        \Tilde{\set{E}}_i^B (\cdot) = \set{E}_i^B(\cdot)+\Tr[(\mathds{1}_B-e_i^B) \, \cdot]\Tilde \varrho_B \, .
    \end{equation}
    Both terms are CP ($\mathds{1}_B - e_i^B \geq 0$) and the whole term is TP.
    So we have:
    \begin{align}
        &\Tr_B[\set{E}(a \otimes b)] = \sum_i c_i \set{E}_i^A(a) \Tr[e_i^B b] \\
        &= \Phi(a) \Tr(b) \pm \sum_i c_i \set{E}_i^A(a) \Tr[b] \\
        &\Leftrightarrow \sum_i c_i \set{E}_i^A(a)\Tr[(\mathds{1}_B-e_i^B) \, b] \\
        &= \left(\sum_i c_i \set{E}_i^A-\Phi \right)(a)\Tr[b]
    \end{align}
    By plugging in we therefore have for the bipartite channel:
    \begin{gather}
        \set{E}=\sum_i c_i \set{E}_i^A \otimes \set{E}_i^B \\
        =\sum_i c_i \set{E}_i^A \otimes \tilde{\set{E}}_i^B - \sum_i c_i \set{E}_i^A \otimes \Tr[(\mathds{1}_B-e_i^B) \, \cdot ] \Tilde \varrho_B \\
        =\sum_i c_i \set{E}_i^A \otimes \Tilde{\set{E}}_i^B+\left(\Phi - \sum_i c_i \set{E}_i^A \right) \otimes \Tr[\cdot] \Tilde \varrho_B \label{eq:bip-E-almost-aff-combo}
    \end{gather}
    Since $(\Phi - \sum_i c_i \set{E}_i^A) \in \mbox{HP}_A$ we can once again invoke the local spanning properties used in \Cref{lemma_1_app_A} and write it as an affine combination $\sum_j r_j \Tilde{\set{E}}_j^A$. To make the whole expression affine, we recycle the padding trick as $0 \in \mbox{CPTN}_A$ and write \Cref{eq:bip-E-almost-aff-combo} as
    \begin{equation}
        \sum_i c_i \set{E}_i^A \otimes \Tilde{\set{E}}_i^B + \sum_j r_j \Tilde{\set{E}}_J^A \otimes \Tr[\cdot]\Tilde \varrho_B - \sum_j r_j 0 \otimes \Tr[\cdot] \Tilde \varrho_B \, .
    \end{equation}
    For product elements we consequently have CPTN maps acting on  $A$, CPTP maps acting on $B$ and the coefficients sum to 1. However, we also want to consider entangled states, i.e.\ affine combinations $\varrho_{AB} = \sum_i s_i \varrho_i^A \otimes \varrho_i^B$ as products span the whole bipartite state space.
    Since above expressions have been linear though, this will clearly be respected.
\end{proof}
In words: classical side information is needed only on the partitions that send information across the cut, while the receiving partitions can be restricted to channels. 
Intersecting \Cref{prop:one-way} with its counterpart for the opposite direction recovers the characterization of maps that are nonsignaling in both directions as combinations of products of local channels~\cite{PhysRevA.88.022318}. These
statements concern the existence of a decomposition only; whether restricting the receiving partition to channels can increase the optimal sampling overhead is left open.
\begin{rem}
    Note that in \Cref{prop:one-way} we restricted ourselves to bipartite channels, even though the properties we used from \Cref{lemma_1_app_A} hold for all $\mbox{HP}_{AB}$ maps. This is due to the way nonsignaling is defined, inducing further restrictions.
    If $\set{E} \in \mbox{HP}_{AB}$ the 'if' direction fails when the marginal of $\set{E}$ is not CPTP, a channel $\Phi$ i.g.\ cannot compensate for, but we must have $\Tr_B[\set{E}(X)]=\Phi(\Tr_B[X])$.

    For example, consider $\set{E}=\frac{\mbox{id}_A}{2} \otimes \mbox{id}_B$, which is an affine combination of a CPTN and a CPTP map. If $\set{E}$ is nonsignaling from $B$ to $A$, there must be a channel $\Phi(a) = \frac{a}{2}$, which is impossible.
    Hence, if we want to generalize \Cref{prop:one-way} to $\mbox{HP}_{AB}$, we have to relax the conditions on $\Phi$ and thus change the definition of nonsignaling.
\end{rem}

\section{Proofs of section III.B}
\label{ZX_proofs}

In this appendix, we present the two proofs required in \reffigure{templates} from \refsect{alg_MCU}; we assume previous knowledge of ZXH calculus. 

The first proof is presented in \reffigure{ZX_proof}. The copy done in (3) does not depend on the amount of controls in the partition above the ancilla, and each copy will connect to each different $H$ box in the partition below. The connection only requires all the control phases in the partition below to share a Z-spider on the ancilla; this is always satisfied by construction.  

The second proof is presented in \reffigure{ZX_meas}. As in the first proof, we only require all the control phases in the partition below to share a Z-spider on the ancilla.

\begin{widetext}
\begin{minipage}{\textwidth}
    \centering
    \ctikzfig{ZX_proof}
    
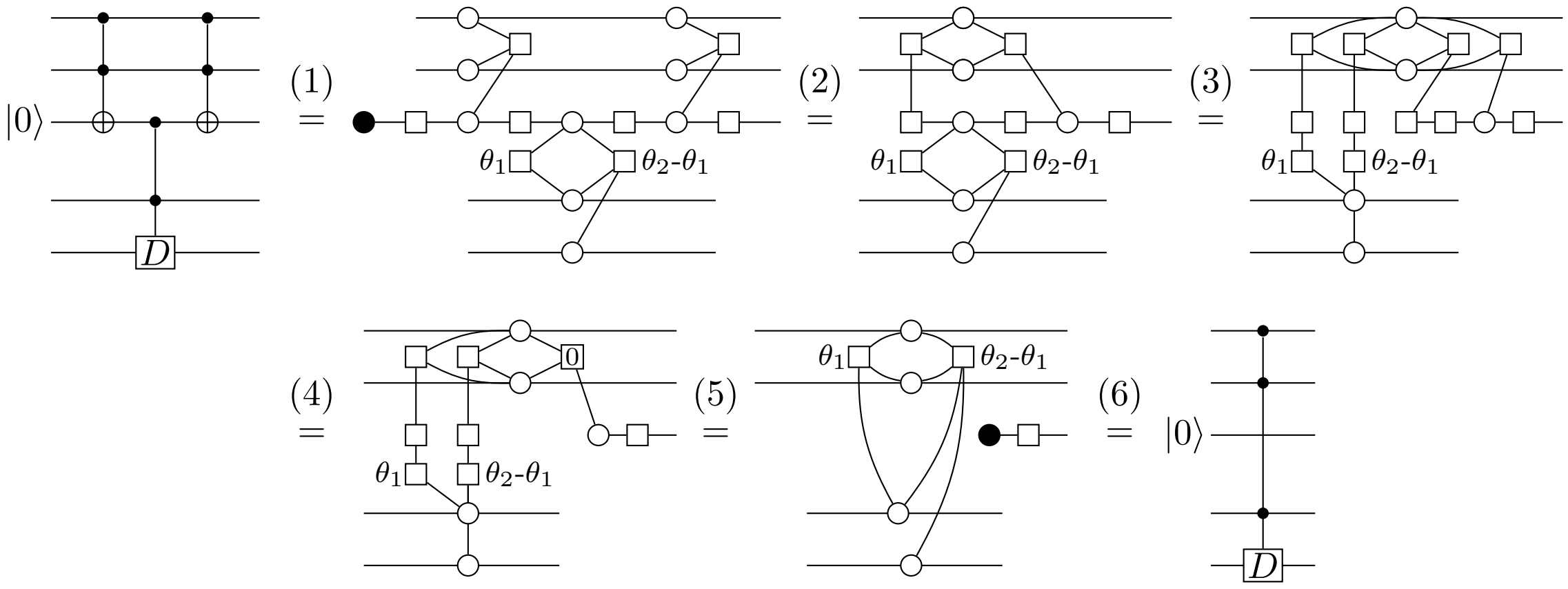
\captionof{figure}{For this proof, we will rely on equations from Ref.~\cite{vandewetering2020zxcalculusworkingquantumcomputer}; notice that while in this paper the label of $H$ boxes denotes the phase, in that review it denotes the entire exponential. First, we write as ZXH diagrams the Toffoli and CCD, by using \cref{ZXH_CCX} and \cref{ZXH_CCD}, landing in (1). By merging the top Z-spiders (Eq.47), we end up in (2). It is important to note how an $H$ box with an $H$ on one of its leg behaves like an AND (Eq.131). Since copying a classical operation into $n$ wires is equivalent to applying it independently on such wires (Eq.136), we end up in (3). We can merge the $H$ boxes on the right side, since they share the same legs (Eq.144) and the resulting phase is null (4). Now, we can use (Eq.139) to explode the $H$ box with null phase, and fuse the left $H$ boxes vertically (Eq.133), reaching (5). We recognize the circuitry structure of MCD(0,1,3;4) (6).}
    \label{ZX_proof}
\end{minipage}
\vspace{0.5cm}

\begin{minipage}{\textwidth}
    \centering
    \ctikzfig{meas_row}
    
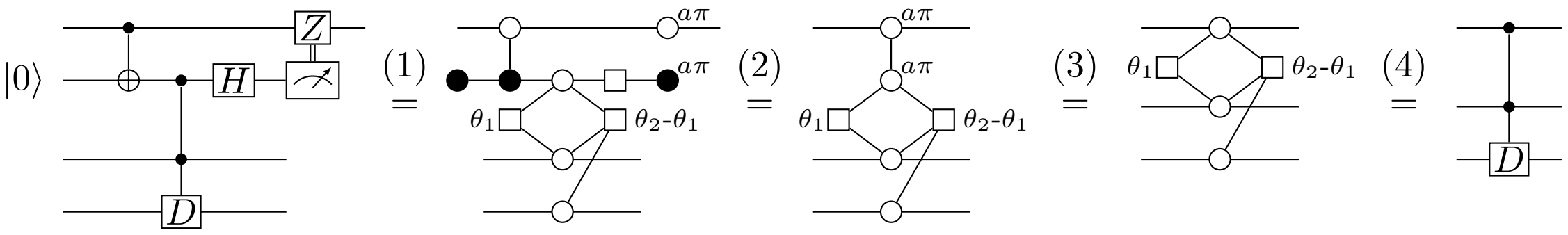
\captionof{figure}{For this proof, we will rely on equations from Ref.~\cite{vandewetering2020zxcalculusworkingquantumcomputer}; notice that while in this paper the label of $H$ boxes denotes the phase, in that review it denotes the entire exponential. First, we write as ZXH diagrams the CCD (by using \cref{ZXH_CCD}) and the measurement (as in Eq.82), landing in (1). Since $a \in \{0,1\}$, we just apply usual spider rules to reach (2) and (3). We recognize the circuitry structure of CCD(0,1;2) (4).}
    \label{ZX_meas}
\end{minipage}

\vspace{0.3cm}
\end{widetext}

\section{Proofs of section IV.A}
\label{appendix_1}

In this appendix, we provide the proofs of the circuits drawn in \reffigure{appendix_1_circuit}, used in \reffigure{teleportation_comparison}. It is easy to prove \reffigure{appendix_1_circuit}(left) through ZXH calculus, but we prefer to use an alternative approach, since \reffigure{appendix_1_circuit}(right) has a classically conditioned $U\, | \, U^{2} = \mathbbm{1}$, which might be both a Pauli and an Hadamard.

\begin{figure*}
    \centering
    \includegraphics[width=0.97\linewidth]{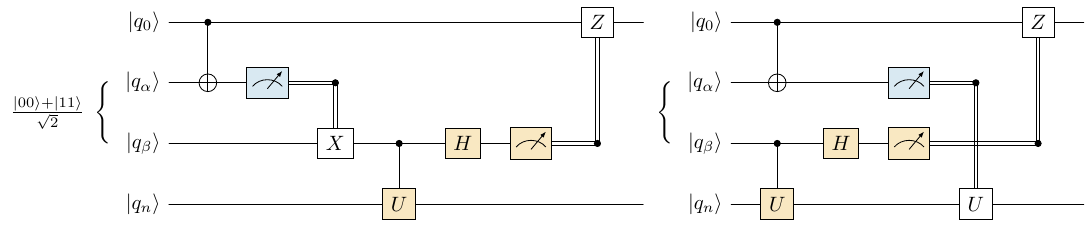}
\caption{(left) $CU$ gate teleportation ($\forall U$). (right) Optimized $CU$ gate teleportation ($\forall U \mid U^{2}=\mathbbm{1}$)}
\label{appendix_1_circuit}
\end{figure*}
\vspace{0.3cm}

\textbf{Theorem 1.} Circuit (left) implements $CU(0;n)$.
\begin{proof}
Given $\ket{q_{0}}=\alpha \ket{0} + \beta \ket{1}$ and $\ket{q_{n}}=\gamma \ket{0} + \delta \ket{1}$, an arbitrary gate $CU(0;n)$ works as follows:
\begin{equation}
\begin{split}
& C_{0}U_{n}\Big(\alpha \big(\gamma\ket{00} + \delta\ket{01}\big) + \beta\big(\gamma \ket{10} + \delta \ket{11}\big)\Big) \\
& = \alpha \big(\gamma\ket{00} + \delta\ket{01}\big) + \beta U_{n}\big(\gamma \ket{10} + \delta \ket{11}\big)
\end{split}
\end{equation}
Let us now implement it with the teleportation based method, by applying the following operations to the same initial state:
\begin{enumerate}
 \item Prepare a Bell pair on the ancillas, and bleed-in information with the first $CX$:
 \begin{equation}
  \frac{1}{\sqrt{2}} \Big[\Big( \alpha\big( \ket{000} + \ket{011}\big) + \beta\big(\ket{110}+\ket{101}\big)\Big)\big(\gamma\ket{0}+\delta\ket{1}\big)\Big]
 \end{equation}
 \item Measure $\ket{q_{\alpha}}$, and apply the classically conditioned $X$; both branches $\bra{0}$ and $\bra{1}$ are:

 \begin{equation} 
  \frac{1}{\sqrt{2}} \Big[ \Big(\alpha\ket{00} + \beta\ket{11}\Big)\big(\gamma\ket{0}+\delta\ket{1}\big) \Big] 
 \end{equation}


 \item Apply the only $CU$:
 \begin{equation}
  \frac{1}{\sqrt{2}} \Big[ \alpha\big( \gamma\ket{000}+\delta\ket{001} \big) + \beta U_{n} \big( \gamma\ket{110} + \delta\ket{111} \big) \Big]
 \end{equation}

 \item Complete with $H$, the measurement and the classically conditioned $Z$:
 \begin{equation}
 \begin{split}
   \inlinecircle \hspace{0.2cm} &\textbf{Branch $\bra{00}$ and $\bra{01}$} \\
   &\frac{1}{2}\Big[ \alpha\big( \gamma\ket{00} + \delta\ket{01} \big) + \beta U_{n}\big( \gamma\ket{10}+\delta\ket{11}\big) \Big] \hspace{4cm}\\
   \inlinecircle \hspace{0.2cm} &\textbf{Branch $\bra{10}$ and $\bra{11}$} \\
   &\frac{1}{2}\Big[ \alpha\big( \gamma\ket{00} + \delta\ket{01} \big) + \beta U_{n}\big( \gamma\ket{10}+\delta\ket{11}\big) \Big] \hspace{4cm}
\end{split}
 \end{equation}


\end{enumerate}

Each outcome occurs with probability $1/4$ and leaves $C_0U_n$ applied to the input, also when the input is entangled with other qubits. Averaging over the outcomes, the circuit therefore implements $C_0U_n$ deterministically $\forall U$.
\end{proof}

\noindent
\textbf{Theorem 2.} Circuit (right) implements $CU(0;n)$.
\begin{proof}
Given $\ket{q_{0}}=\alpha \ket{0} + \beta \ket{1}$ and $\ket{q_{n}}=\gamma \ket{0} + \delta \ket{1}$, an arbitrary gate $CU(0;n)$ works as follows:
\begin{equation}
\begin{split}
& C_{0}U_{n}\Big(\alpha \big(\gamma\ket{00} + \delta\ket{01}\big) + \beta\big(\gamma \ket{10} + \delta \ket{11}\big)\Big) \\
& = \alpha \big(\gamma\ket{00} + \delta\ket{01}\big) + \beta U_{n}\big(\gamma \ket{10} + \delta \ket{11}\big)
\end{split}
\end{equation}
Let us now implement it with the teleportation based method, and let us consider a more general circuit than the one depicted, in order to retrieve the exact constraint: let the Pauli correction $U_{n}$ be written as a general matrix $O_{n}$. We apply the following operations to the same initial state:
\begin{enumerate}
 \item Prepare a Bell pair on the ancillas and bleed-in information with the first $CX$:
 \begin{equation}
  \frac{1}{\sqrt{2}} \Big[\Big( \alpha\big( \ket{000} + \ket{011}\big) + \beta\big(\ket{110}+\ket{101}\big)\Big)\big(\gamma\ket{0}+\delta\ket{1}\big)\Big]
 \end{equation}
 \item Apply the first $CU$:
    \begin{equation}
    \begin{split}
     &\frac{1}{\sqrt{2}}\Big[
     \alpha\ket{0} \Big(  \gamma \big( \ket{00} + U_{n}\ket{11} \big)\ket{0} + \delta\big(\ket{00}+U_{n}\ket{11}\big)\ket{1} \Big)\\
     &+ \beta\ket{1} \Big(  \gamma \big( \ket{10} + U_{n}\ket{01} \big)\ket{0} + \delta\big(\ket{10}+U_{n}\ket{01}\big)\ket{1} \Big)
     \Big]
     \end{split}
    \end{equation}
  \item Complete with $H$, the two measurements and classically conditioned gates, and neglect global phases:
  \begin{equation}
  \begin{split}
   \inlinecircle \hspace{0.2cm} &\textbf{Branch $\bra{00}$ and $\bra{01}$} \\
   &\frac{1}{2}\Big[ \alpha\big( \gamma\ket{00} + \delta\ket{01} \big) + \beta U_{n}\big( \gamma\ket{10}+\delta\ket{11}\big) \Big]\\
   \inlinecircle \hspace{0.2cm} &\textbf{Branch $\bra{10}$ and $\bra{11}$} \\
   &\frac{1}{2}\Big[ \alpha O_{n}U_{n}\big( \gamma\ket{00} + \delta\ket{01} \big) + \beta O_{n}\big( \gamma\ket{10}+\delta\ket{11}\big) \Big]
\end{split}
 \end{equation}

\end{enumerate}
Each outcome occurs with probability $1/4$ and leaves $C_0U_n$ applied to the input, also when the input is entangled with other qubits. Averaging over the outcomes, the circuit therefore implements $C_0U_n$ deterministically only if $O_{n}=U_{n}$ (up to a phase) and $U_{n}^{2} = \mathbbm{1}$ (exactly).
\end{proof}

\bibliography{references}

\end{document}